\documentclass{egpubl}
\usepackage{eurovis2027}

\preprint

\CGFccby

\usepackage[T1]{fontenc}
\usepackage{textalpha}
\usepackage{dfadobe}
\usepackage{cite}
\BibtexOrBiblatex
\electronicVersion
\PrintedOrElectronic
\ifpdf \usepackage[pdftex]{graphicx} \pdfcompresslevel=9
\else \usepackage[dvips]{graphicx} \fi
\graphicspath{{figures/}}
\usepackage{egweblnk}

\usepackage{xcolor}
\usepackage{booktabs}
\usepackage{calc}
\usepackage{tabularx}

\usepackage{tikz}
\newcommand{\dotfull}{\inlinefigure{supported}}
\newcommand{\dothalf}{\inlinefigure{in-part}}
\newcommand{\dotnone}{\inlinefigure{absent}}
\newcommand{\hasagent}{\inlinefigure{agent}}
\newcommand{\position}[2]{\shortstack{\scriptsize\inlinefigure{#1}\\[2pt]\scriptsize #2}}
\DeclareRobustCommand{\posicon}[1]{\mbox{\raisebox{-0.22em}{\includegraphics[height=1.15em]{#1}}}}
\newcommand{\layerhead}[1]{\makebox[\widthof{\scriptsize Computation}]{\scriptsize #1}}
\newcommand{\rowgroup}[1]{\multicolumn{8}{@{}l}{\itshape #1}\\[-1pt]}

\newcommand{\req}[1]{\hyperref[req:r#1]{R#1}}
\usepackage{graphicx}
\usepackage{accsupp}
\makeatletter
\DeclareRobustCommand{\inlinefigure}[1]{%
  \@ifundefined{inlinefigure@#1}%
    {\PackageError{inline}{No inline figure is named #1}{Export and sync the publication.}}%
    {\mbox{\@nameuse{inlinefigure@#1}}}}
\@namedef{inlinefigure@person}{\raisebox{-0.2em}{\includegraphics[height=0.96em]{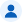}}}
\@namedef{inlinefigure@ana}{\raisebox{-0.2em}{\includegraphics[height=0.96em]{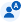}}}
\@namedef{inlinefigure@ben}{\raisebox{-0.2em}{\includegraphics[height=0.96em]{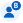}}}
\@namedef{inlinefigure@agent}{\raisebox{-0.2em}{\includegraphics[height=0.96em]{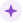}}}
\@namedef{inlinefigure@s1}{\BeginAccSupp{method=escape,ActualText=S1}\raisebox{-0.22em}{\includegraphics[height=1em]{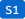}}\EndAccSupp{}}
\@namedef{inlinefigure@s2}{\BeginAccSupp{method=escape,ActualText=S2}\raisebox{-0.22em}{\includegraphics[height=1em]{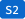}}\EndAccSupp{}}
\@namedef{inlinefigure@select}{\BeginAccSupp{method=escape,ActualText=Select}\raisebox{-0.075em}{\includegraphics[height=0.667em]{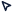}}\EndAccSupp{}}
\@namedef{inlinefigure@activity}{\BeginAccSupp{method=escape,ActualText=activity marker}\raisebox{-0.1em}{\includegraphics[height=0.78em]{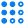}}\EndAccSupp{}}
\@namedef{inlinefigure@identified-elements}{\raisebox{-0.12em}{\includegraphics[height=0.95em]{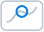}}}
\@namedef{inlinefigure@graph-of-computation}{\raisebox{-0.12em}{\includegraphics[height=0.95em]{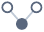}}}
\@namedef{inlinefigure@edit-stream}{\raisebox{-0.12em}{\includegraphics[height=0.95em]{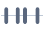}}}
\@namedef{inlinefigure@agent-channel}{\raisebox{-0.12em}{\includegraphics[height=0.95em]{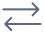}}}
\@namedef{inlinefigure@view-person}{\raisebox{-0.5em}{\includegraphics[height=2.3em]{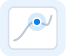}}}
\@namedef{inlinefigure@view-agent}{\raisebox{-0.5em}{\includegraphics[height=2.3em]{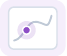}}}
\@namedef{inlinefigure@computation-person}{\raisebox{-0.5em}{\includegraphics[height=2.3em]{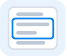}}}
\@namedef{inlinefigure@computation-agent}{\raisebox{-0.5em}{\includegraphics[height=2.3em]{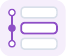}}}
\@namedef{inlinefigure@intent-person}{\raisebox{-0.5em}{\includegraphics[height=2.3em]{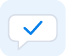}}}
\@namedef{inlinefigure@intent-agent}{\raisebox{-0.5em}{\includegraphics[height=2.3em]{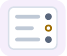}}}
\@namedef{inlinefigure@supported}{\BeginAccSupp{method=escape,ActualText=full}\raisebox{-0em}{\includegraphics[height=0.62em]{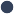}}\EndAccSupp{}}
\@namedef{inlinefigure@in-part}{\BeginAccSupp{method=escape,ActualText=part}\raisebox{-0em}{\includegraphics[height=0.62em]{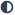}}\EndAccSupp{}}
\@namedef{inlinefigure@absent}{\BeginAccSupp{method=escape,ActualText=none}\raisebox{-0em}{\includegraphics[height=0.62em]{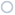}}\EndAccSupp{}}
\makeatother

\DeclareRobustCommand{\ana}{\mbox{\inlinefigure{ana}\kern0.14em Ana}}
\DeclareRobustCommand{\ben}{\mbox{\inlinefigure{ben}\kern0.14em Ben}}
\DeclareRobustCommand{\agent}{\mbox{\inlinefigure{agent}\kern0.14em agent}}
\DeclareRobustCommand{\lensselect}{\inlinefigure{select}}
\DeclareRobustCommand{\lensactivity}{\inlinefigure{activity}}
\def\selname S#1{s#1}
\DeclareRobustCommand{\sel}[1]{\inlinefigure{\selname#1}}

\usepackage{etoolbox}
\makeatletter
\newcommand{\spacingpatch}[3]{\patchcmd{#1}{#2}{#3}{}{\PackageError{paper}{A spacing patch no longer matches egpubl.cls}{}}}
\spacingpatch{\@makecaption}{\vskip 6pt}{\vskip 4pt}
\spacingpatch{\@makecaption}{\vskip 6pt}{\vskip 2pt}
\def\section{\@startsection{section}{1}{\z@}{-8pt plus -1pt minus -1pt}{0.001pt}{\raggedright\reset@font\normalsize\bfseries}}
\def\subsection{\@startsection{subsection}{2}{\z@}{-6pt plus -1pt minus -1pt}{0.001pt}{\raggedright\reset@font\normalsize\bfseries}}
\def\paragraph{\@startsection{paragraph}{4}{\z@}{4pt plus 1pt minus 1pt}{-0.5em}{\reset@font\normalsize\bfseries}}
\spacingpatch{\thebibliography}{\subsection*{References}}{\subsection*{References}\vspace{5pt}}
\spacingpatch{\thebibliography}{\itemsep 4pt plus 1pt minus 1pt}{\itemsep 0pt plus .5pt}
\spacingpatch{\thebibliography}{}{}
\DeclareUrlCommand\path{\urlstyle{tt}\mathchardef\UrlBreakPenalty=10000 \mathchardef\UrlBigBreakPenalty=10000 }
\g@addto@macro\UrlBreaks{\do\-}
\newcommand{\needlines}[1]{\par\penalty-100\ifdim\dimexpr\pagegoal-\pagetotal\relax<#1\baselineskip\break\fi}
\spacingpatch{\@maketitle}{\vspace*{10pt}}{\vspace*{-15pt}}
\spacingpatch{\@maketitle}{\vskip 35pt}{\vskip 14pt}
\spacingpatch{\@maketitle}{\vskip 46pt}{\vskip 18pt}
\spacingpatch{\endabstract}{\addvspace{25pt}}{\addvspace{10pt}}
\makeatother

\title[marimo-lens: The Computation and Intent Behind Every Output]%
      {Where Did This Come From, and Why? Giving Agents the Computation and Intent Behind Every Output with marimo-lens}

\author[P. F. Gyarmati, T. Manz, D. Moritz \& M. El-Assady]
{\parbox{\textwidth}{\centering Péter Ferenc Gyarmati$^{1}$\orcid{0009-0006-6122-2709},
    Trevor Manz$^{2}$\orcid{0000-0001-7694-5164},
    Dominik Moritz$^{3}$\orcid{0000-0002-3110-1053}
    and Mennatallah El-Assady$^{1}$\orcid{0000-0001-8526-2613}}
  \\
  \unskip{\parbox{\textwidth}{\centering $^1$ETH Zurich, Switzerland\\
      $^2$marimo, CoreWeave, Inc., USA\\
      $^3$Carnegie Mellon University, USA}}
}

\AtBeginDocument{%
}

\makeatletter
\newcommand{\suppitem}[3]{%
  \@namedef{supp@id@#1}{#2}%
  \@namedef{supp@path@#1}{#3}%
}
\DeclareRobustCommand{\supp}[1]{%
  \@ifundefined{supp@id@#1}{%
    \PackageError{supplement}{Unknown supplement key `#1'}{Declare `#1' with \string\suppitem\space in supplement.tex.}%
  }{%
    \@nameuse{supp@id@#1}%
  }%
}
\makeatother

\suppitem{code}{C1}{code/}

\suppitem{example}{E1}{running-example/}

\suppitem{language-models}{D1}{studies/language-models/}
\suppitem{comparison-matrix}{D2}{studies/comparison-matrix/}
\suppitem{notebook-histories}{D3}{studies/notebook-histories/}
\suppitem{status-accuracy}{D4}{studies/status-accuracy/}
\suppitem{view-address}{D5}{studies/view-address/}
\suppitem{agents}{D6}{studies/agent-experiments/}

\suppitem{fig-states}{F1}{figures/lens-states.pdf}
\suppitem{fig-trail}{F2}{figures/trail.pdf}
\suppitem{fig-intent}{F3}{figures/intent.pdf}

\suppitem{vid-where}{V1}{videos/where-did-this-come-from.mp4}
\suppitem{vid-why}{V2}{videos/and-why.mp4}

\begin{document}

\teaser{
  \includegraphics[width=\linewidth]{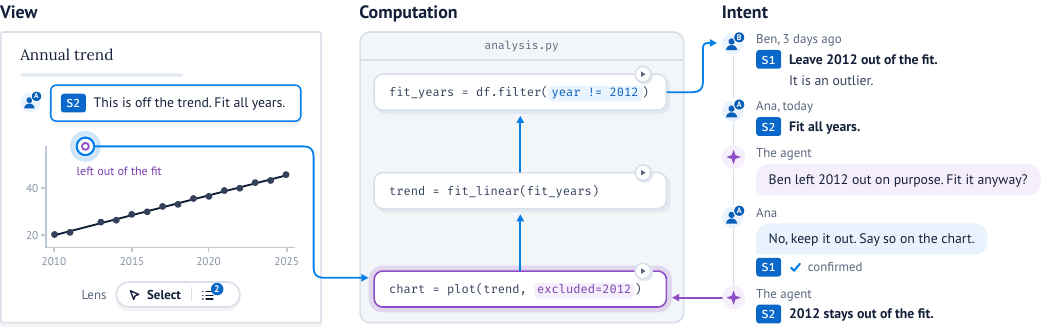}
  \centering
  \caption{With Lens~\lensselect, \ana{} selects the 2012 outlier on a report's chart and asks the \agent{} to fit all years (\sel{S2}). Lens resolves \sel{S2} across the three layers of the Lens graph: the chart in the view, the computation blocks behind the chart, and earlier requests, here \ben{}'s request to leave the outlier out (\sel{S1}). Because Lens delivers \ben{}'s earlier request in the graph cut, the \agent{} sees that fitting all years, as \ana{} asked, would undo \ben{}'s request and asks first. \ana{} decides to preserve \ben{}'s earlier decision, and through Lens the \agent{} shows its activity (purple) on the chart where \ana{} started the request.}
  \label{fig:teaser}
}

\maketitle
\hypersetup{pdftitle={Where Did This Come From, and Why? Giving Agents the Computation and Intent Behind Every Output with marimo-lens},
  pdfauthor={Péter Ferenc Gyarmati, Trevor Manz, Dominik Moritz, Mennatallah El-Assady}}

\begin{abstract}
Analysts delegate data work to coding agents and ask for changes by pointing at
an output, such as a chart bar or a report number. Yet current tools pass the
agent only that output, often as a screenshot, and leave out how it was
computed and why. Without the earlier requests behind the computation, the
agent can satisfy a new request but silently undo an earlier one. Drawing on
7,293 Observable notebook histories, we therefore introduce Lens, which builds
and navigates an extended provenance graph, the Lens graph, spanning view,
computation, and intent. With Lens, analysts point at outputs through its
interface, and agents call Lens tools to read the computation and earlier
requests behind them, then point back. We implement Lens in marimo-lens
for marimo, a reactive Python notebook. In three experiments on public team
notebooks, we found that every agent with marimo-lens located the computation
behind a pointed output more accurately and reported earlier requests on it,
with far fewer input tokens for agents that cannot read images. When a new
request conflicted with an earlier one, agents with marimo-lens undid the
earlier change far less often. We release marimo-lens as open source and report
its early use.


\printccsdesc
\end{abstract}

\section{Introduction}
\label{sec:introduction}

\begin{figure*}[t]
  \centering
  \includegraphics[width=\textwidth]{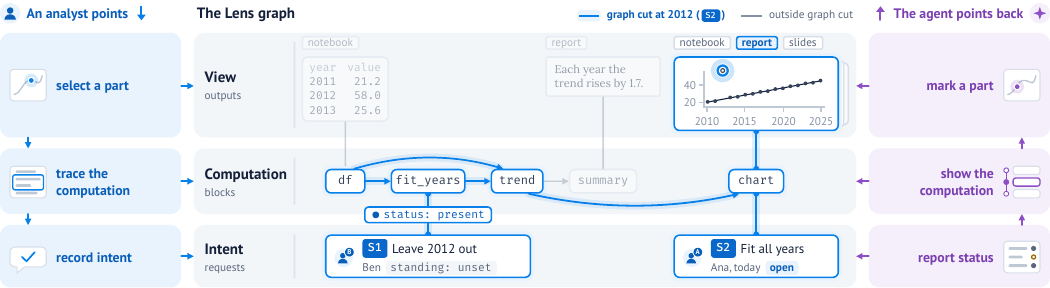}
  \caption{The Lens graph is an extended provenance graph in three layers (view, computation, and intent), paired with six positions for pointing in and back. In the view layer, outputs assembled from one graph of computation span several documents, such as a notebook, a report, and slides. Each output links to the computation blocks that produce and feed it, and those blocks link to requests in the intent layer that record reasons for changes. On the left (blue), the analyst points in to select a part, trace the computation, and record intent. On the right (purple), the agent points back to mark a part, show the computation, and report status. Highlighted in blue, \ana{}'s graph cut at 2012~(\sel{S2}) collects the chart, the producing and upstream blocks, and \ben{}'s earlier request (\sel{S1}) with status and standing.}
  \label{fig:model}
\end{figure*}

Coding agents driven by large language models have become collaborators in data
analysis: analysts state what they want, and agents implement and execute the
computations that render outputs such as charts, tables, numbers, and
prose~\cite{sunSurveyLargeLanguage2025,dhanoa_agenticVis_2025}. To revise an
analysis, analysts point at an \emph{output} (any visible result of a
computation) and ask about ``this'', a \emph{deictic} reference grounded in
what they point at~\cite{hillDeixisFutureVisualization1991}. Between
colleagues, such references work because both share knowledge of the work
behind the output. An agent, however, receives only the output. To act on the
request, the agent needs both the computation behind the output and the earlier
requests on that computation, capturing the decisions people made and their
reasons.

As a concrete example, consider \autoref{fig:teaser}. \ana{} reads a report
charting one value per year with a fitted trend line. She points at 2012, far
above the line, and asks the \agent{} to fit all years (\sel{S2}, the label of
her selection). The fit skips 2012 on purpose: three days earlier, \ben{} asked
to leave 2012 out as an outlier (\sel{S1}). The \agent{} can directly remove
\ben{}'s filter to redraw the trend line, which silently undoes \ben{}'s
request: a change that is still present in the computation (its change
\emph{status}) for a request that nobody withdrew (its request
\emph{standing}). Coding agents often undo earlier work this way: across six
language models, 40\% to 73\% of evolving coding tasks lose behavior
established in an earlier
turn~\cite{huangRegressionAccumulationMultiturn2026}.

Recent systems let an analyst point at a part of a
chart~\cite{chenInterChatEnhancingGenerative2025},
text~\cite{massonDirectGPTDirectManipulation2024}, or a
dashboard~\cite{dhanoaHeyDashboardSupporting2026} and pass the pointed output
to the agent as text or a screenshot. Analysts delegate the implementation of
computation to agents and review the rendered outputs, but a request on a
visible part still requires the agent to edit the computation behind that
output. The agent must reconstruct that computation, which is hard when the
steps that load, filter, and transform data lie far upstream of the rendered
output~\cite{headManagingMessesComputational2019}. A textual request rarely
names upstream computation, and language models lose accuracy across long-range
dependencies~\cite{assogbaEvaluatingLongRange2025}. A screenshot works only for
agents that read images, and 35\% of the 1,085 tool-calling language models on
\mbox{models.dev}~\cite{modelsDevCatalog2026} read text alone (snapshot in
supplement~\supp{language-models}).

Even when an agent locates the computation behind a pointed output, that
computation shows \emph{how} the output was produced and leaves out \emph{why}.
Notations for expressing computation (code, queries, or declarative specs)
encode choices such as leaving a year out of a fit and rarely record the
reason. In our example, \ben{} stated his reason in conversation, and the
filter (\texttt{year != 2012}) records only \emph{what} was excluded. Without
both the computation behind an output and the intent behind that computation,
an agent can satisfy a new request while silently undoing an earlier one.

Some agents cannot reconstruct upstream computation, and no agent can recover
unrecorded intent. We therefore connect outputs, computation, and intent in an
extended provenance graph, the \emph{Lens graph} (\autoref{fig:model}),
organized into three \emph{layers}. The \emph{view} layer contains rendered
outputs such as charts, tables, or numbers. The \emph{computation} layer
connects \emph{computation blocks}, such as cells, queries, or declarative
specs, that feed one another and render outputs. The \emph{intent} layer
captures why changes were made, represented as, for example, \emph{requests},
comments, or git commits. \emph{Lens} is the instrument that builds the Lens
graph on any \emph{host} (such as a notebook, data app, or computed document).
Analysts operate Lens through a visual interface, and agents call Lens through
tools~\cite{schickToolformerLanguageModels2023}. When an analyst selects a part
of an output, Lens extracts that output's \emph{graph cut}: the output, the
computation blocks that render and feed the output, and earlier requests on
those blocks. Pointing both ways across the view, computation, and intent
layers gives six \emph{positions}: the analyst points in (select a part, trace
the computation, record intent), and the agent points back where the analyst
looks (mark a part, show the computation, report
status)~\cite{clarkPointingPlacing2003}. In \autoref{fig:teaser}, the graph cut
at 2012 (\sel{S2}) contains the computation block that renders the chart, the
filter two steps upstream, and \ben{}'s request (\sel{S1}), so the \agent{}
asks \ana{} first and places its answer where \ana{} pointed.

In our VISxGenAI workshop paper, we introduced an early prototype of
marimo-lens for notebook selections~\cite{gyarmatiPointReviseReview2026}. In
this paper, we extend that work to capture intent and generalize the design
beyond notebooks into a host-independent model, making four contributions.
\textbf{A study of notebook histories} (\autoref{sec:histories}) across 7,293
public histories and 17,328 cell comments shows how view, computation, and
intent diverge and derives requirements \req{1}--\req{3}. \textbf{The Lens
graph} (\autoref{sec:lens-graph}) is an extended provenance graph that links
outputs, computation blocks, and requests across three layers. It defines the
six positions and the graph cut Lens extracts for an agent, separates derived
\emph{status} from stated \emph{standing}, and specifies the capabilities a
host must expose. \textbf{marimo-lens} (\autoref{sec:lens}) is an open-source
implementation of Lens for marimo~\cite{marimoMarimoReactivePython2023}
(\href{https://github.com/marimo-team/marimo-lens}{\nolinkurl{github.com/marimo-team/marimo-lens}}). \textbf{Validation}
(\autoref{sec:validation}) rates 29 prior systems across the six positions and
evaluates four coding agents in three experiments on public team notebooks.
With marimo-lens, agents found the computation behind an output in 99\%
of runs (39\% from the question alone), reported earlier requests in 95\%, and
undid a conflicting earlier change in only 15\% (96\% from the cell's name).

\section{Related Work}
\label{sec:related}

We rate 29 prior systems in \autoref{tab:matrix} across the six positions of
\autoref{fig:model}, pairing how the analyst points into and how the agent
points back within the view, computation, and intent layers.

\begin{table}[t]
  \centering\footnotesize
  \caption{Under our criteria, no prior system fully supports a position in all three layers of
    \autoref{fig:model}, whereas marimo-lens (last row, our own reading, rated in marimo's
    editor) fully supports all six
    (\autoref{sec:model-validation}). In each layer, the analyst points in (blue column)
    and the agent or interface points back (purple column). A full dot (\dotfull) indicates full support, a half dot
    (\dothalf) partial support (such as a whole output only or one computation
    block), and a ring (\dotnone) no support. The last column (\hasagent) marks
    AI-agent systems. Rating criteria appear in supplement~\supp{comparison-matrix}.}
  \label{tab:matrix}
  \setlength{\tabcolsep}{0pt}
  \begin{tabular*}{\columnwidth}{@{}l@{\extracolsep{\fill}}cc@{\hskip 4pt}cc@{\hskip 4pt}cc@{\hskip 4pt}c@{}}
    & \multicolumn{2}{c}{\layerhead{View}} & \multicolumn{2}{c}{\layerhead{Computation}} & \multicolumn{2}{c}{\layerhead{Intent}} & \\
    \cmidrule(lr){2-3}\cmidrule(lr){4-5}\cmidrule(lr){6-7}
    System & \position{view-person}{select} & \position{view-agent}{mark} & \position{computation-person}{trace} & \position{computation-agent}{show} & \position{intent-person}{record} & \position{intent-agent}{report} & \scriptsize AI \\
    \midrule
    \rowgroup{Pointing in the view}
    Discursive patinas~\cite{kauerDiscursivePatinasAnchoring2025} & \dotfull & \dotfull & \dotnone & \dotnone & \dotfull & \dotnone &  \\
    InkSight~\cite{linInkSightLeveragingSketch2023} & \dotfull & \dothalf & \dothalf & \dotnone & \dotfull & \dotnone & \hasagent \\
    DirectGPT~\cite{massonDirectGPTDirectManipulation2024} & \dotfull & \dotfull & \dothalf & \dotnone & \dothalf & \dotnone & \hasagent \\
    InterChat~\cite{chenInterChatEnhancingGenerative2025} & \dotfull & \dotfull & \dothalf & \dothalf & \dothalf & \dotnone & \hasagent \\
    Diana~\cite{dhanoaHeyDashboardSupporting2026} & \dotfull & \dotfull & \dothalf & \dotnone & \dothalf & \dotnone & \hasagent \\
    SlideSAVR~\cite{hanSlideSAVREnablingLive2026} & \dotfull & \dotfull & \dothalf & \dotnone & \dothalf & \dotnone & \hasagent \\
    TailVis~\cite{songTailVisExpressiveChart2026} & \dotfull & \dotnone & \dothalf & \dotnone & \dothalf & \dothalf & \hasagent \\
    Graphy~\cite{reindersConversationalTactileData2026} & \dotfull & \dotfull & \dothalf & \dotnone & \dotnone & \dotnone & \hasagent \\
    ProactiveVA~\cite{zhaoProactiveVAProactiveVisual2026} & \dothalf & \dotfull & \dothalf & \dothalf & \dothalf & \dothalf & \hasagent \\
    D-Tour~\cite{dhanoaDTourSemiAutomaticGeneration2025} & \dothalf & \dothalf & \dotnone & \dotnone & \dothalf & \dotnone &  \\
    Veriscope~\cite{mengVeriscopeProvenanceAwareVerification2026} & \dotfull & \dotfull & \dotfull & \dotfull & \dothalf & \dotnone & \hasagent \\
    \midrule
    \rowgroup{Tracing the computation}
    Code gathering~\cite{headManagingMessesComputational2019} & \dothalf & \dotnone & \dotfull & \dotfull & \dotnone & \dotnone &  \\
    B2~\cite{wuB22020} & \dothalf & \dotnone & \dotfull & \dothalf & \dotnone & \dotnone &  \\
    Loops~\cite{eckeltLoopsLeveragingProvenance2025a} & \dothalf & \dotfull & \dothalf & \dothalf & \dotnone & \dothalf &  \\
    Persist~\cite{gadhavePersistPersistentReusable2024a} & \dothalf & \dotnone & \dothalf & \dotnone & \dothalf & \dothalf &  \\
    NoteFlow~\cite{tianNoteFlowLeveragingCharts2026} & \dothalf & \dothalf & \dotfull & \dotfull & \dotnone & \dothalf &  \\
    Flowco~\cite{freundFlowcoMixedInitiativeAuthoring2025} & \dothalf & \dothalf & \dotfull & \dothalf & \dotfull & \dotfull & \hasagent \\
    Hex~4.0~\cite{koshyIntroducingHex402026} & \dotfull & \dotnone & \dotfull & \dotfull & \dotnone & \dotnone & \hasagent \\
    VACP~\cite{stahleVACPVisualAnalytics2026} & \dothalf & \dothalf & \dothalf & \dotnone & \dotnone & \dothalf & \hasagent \\
    SIA~\cite{chenLinkingHeterogeneousData2026} & \dothalf & \dothalf & \dotfull & \dothalf & \dothalf & \dothalf & \hasagent \\
    \midrule
    \rowgroup{Keeping intent}
    Callisto~\cite{wangCallistoCapturingWhy2020} & \dotfull & \dothalf & \dothalf & \dothalf & \dotfull & \dothalf &  \\
    Data Formulator~2~\cite{wangDataFormulator22025} & \dothalf & \dotnone & \dothalf & \dothalf & \dotfull & \dotnone & \hasagent \\
    VisCanvas~\cite{uenoVisCanvasNodeBasedInterface2026} & \dothalf & \dotnone & \dothalf & \dothalf & \dotfull & \dotnone & \hasagent \\
    Treadstone~\cite{leeTreadstoneSocialMediaInspiredPlatform2026} & \dothalf & \dothalf & \dotnone & \dotnone & \dotfull & \dothalf & \hasagent \\
    Stund~\cite{borowskiStundActivityEnrichedCollaborative2026} & \dothalf & \dothalf & \dothalf & \dotnone & \dothalf & \dotnone & \hasagent \\
    Semantic Commit~\cite{vaithilingamSemanticCommitHelping2025} & \dotnone & \dotnone & \dotnone & \dotnone & \dotfull & \dotfull & \hasagent \\
    IntentLint~\cite{fengIntentLintSupportingIntent2026} & \dotnone & \dotnone & \dotnone & \dothalf & \dotfull & \dotfull & \hasagent \\
    Zoro~\cite{maZoroActiveControls2026} & \dotnone & \dotnone & \dothalf & \dothalf & \dotfull & \dothalf & \hasagent \\
    InterLink~\cite{linInterLinkLinkingText2025} & \dothalf & \dothalf & \dothalf & \dothalf & \dotfull & \dotnone &  \\
    \midrule
    \textbf{marimo-lens} & \dotfull & \dotfull & \dotfull & \dotfull & \dotfull & \dotfull & \hasagent \\
  \end{tabular*}
\end{table}

\paragraph{Pointing in the view omits computation.}
Analysts rely on deixis in visualization~\cite{hillDeixisFutureVisualization1991}
and explain charts by pointing~\cite{hanDeixisCenteredApproachDocumenting2025a}.
Data scientists pasted outputs into chat, including data in nearly 45\% of
prompts~\cite{chopraChallengesUsingConversational2025}. McNutt et
al.~\cite{mcnuttDesignAIpoweredCode2023a} map 14 notebook assistants across
gesture target and other axes, and interviewees favored code-and-output
previews. For selecting parts in the view layer,
Discursive patinas~\cite{kauerDiscursivePatinasAnchoring2025} anchor comments
to chart parts, InkSight~\cite{linInkSightLeveragingSketch2023} maps a chart
sketch to data items, and
DirectGPT~\cite{massonDirectGPTDirectManipulation2024} and
InterChat~\cite{chenInterChatEnhancingGenerative2025} turn selections on text,
code, images, and charts into prompts.
SlideSAVR~\cite{hanSlideSAVREnablingLive2026} similarly pairs slide sketches
with speech, while TailVis~\cite{songTailVisExpressiveChart2026} passes a
clicked part's data record and encoding. To mark parts in the view layer,
Diana~\cite{dhanoaHeyDashboardSupporting2026} highlights dashboard components,
Graphy~\cite{reindersConversationalTactileData2026} marks tactile chart items
per answer sentence, ProactiveVA~\cite{zhaoProactiveVAProactiveVisual2026}
guides analysts in a visual analytics view, and
D-Tour~\cite{dhanoaDTourSemiAutomaticGeneration2025} builds guided tours that
VizPilot~\cite{gnanavelVizPilotAutomatedOnboarding2026} automates.
Veriscope~\cite{mengVeriscopeProvenanceAwareVerification2026} links a brushed
claim to computation and charts in one conversation but omits earlier requests
made across sessions.

\paragraph{Tracing computation omits intent.}
To trace outputs into the computation layer,
VACP~\cite{stahleVACPVisualAnalytics2026} exposes application state as an
interaction graph, SIA~\cite{chenLinkingHeterogeneousData2026} links each
visual element to the tweets and users behind it,
Hex~4.0~\cite{koshyIntroducingHex402026} traces a
selected app output's upstream lineage, and
Flowco~\cite{freundFlowcoMixedInitiativeAuthoring2025} attaches node
requirements to a dataflow graph. In notebooks, where cell dependencies make
dataflow explicit, Code gathering~\cite{headManagingMessesComputational2019}
slices executed cells to a selected result, B2~\cite{wuB22020} writes chart
selections as data queries in a new cell, and
NoteFlow~\cite{tianNoteFlowLeveragingCharts2026} traces chart data through
cells. Other notebook tools track exploration across runs:
Loops~\cite{eckeltLoopsLeveragingProvenance2025a} compares cells and outputs
across runs, Verdant~\cite{keryEffectiveForagingData2019} tracks foraging
history, and Persist~\cite{gadhavePersistPersistentReusable2024a} saves
interactions as data frame operations. None of these systems records who asked
for \ben{}'s filter or why.

\paragraph{Keeping intent rarely links to outputs.}
Block et al.~\cite{blockInfluenceVisualProvenance2022} show that recorded
provenance shapes how the next analyst continues. In the intent layer,
Callisto~\cite{wangCallistoCapturingWhy2020} links team messages to notebook
elements, InterLink~\cite{linInterLinkLinkingText2025} links notebook text to
computation and outputs by hand, and Data
Formulator~2~\cite{wangDataFormulator22025} and
VisCanvas~\cite{uenoVisCanvasNodeBasedInterface2026} store prompts beside data,
computation, or charts. For collaborative discourse,
Treadstone~\cite{leeTreadstoneSocialMediaInspiredPlatform2026} gathers human
and agent claims in one feed, and
Stund~\cite{borowskiStundActivityEnrichedCollaborative2026} records team speech,
chat, and edits on a shared canvas. To report status against prior intent,
Semantic Commit~\cite{vaithilingamSemanticCommitHelping2025} checks new
instructions against an intent document,
IntentLint~\cite{fengIntentLintSupportingIntent2026} checks prompts against
inferred notebook rules, and Zoro~\cite{maZoroActiveControls2026} requires
evidence that an agent followed repository rules. When people override team
rules in chat, language-model memory systems name the active rule in 28\% to 91\% of
cases, and 97\% or more with relevant
evidence~\cite{huEvaluatingLongHorizonMemory2026}.

\paragraph{Pointing back stays in one layer.}
Collaborating analysts rely on reference and
awareness~\cite{heerDesignConsiderationsCollaborative2008}:
sense.us~\cite{heerVoyagersVoyeursSupporting2007} anchors comments to views,
and blind and sighted analysts align attention with multimodal
representations~\cite{zongPointingDataTogether2026}. Agents should make their
focus and intentions visible to supervisors~\cite{kleinTenChallengesMaking2004}
through shared task representations~\cite{heerAgencyPlusAutomation2019}. To
show the computation layer, WaitGPT~\cite{WaitGPTMonitoringSteering2024} diagrams
running steps and Ivie~\cite{yanIvieLightweightAnchored2024} anchors
explanations beside code, while in the intent layer, Lehmann et al.'s writing
agent~\cite{lehmannCollaborativeDocumentEditing2026} replies in the requesting
comment thread. Agent explanations also shape acceptance: in a puzzle task,
people accepted 78\% of wrong placements after a default message, against 36\%
after a message stating or hedging the agent's
action~\cite{poelitzReferentialUncertaintyHuman2026}. Each system lets an agent
point back in one layer only: view, computation, or intent.

The closest prior systems, Veriscope, Hex~4.0, Flowco, Discursive patinas,
InkSight, and Callisto, each fully support two of the three layers
(\autoref{tab:matrix}). The Lens graph links a selection in the view to both
the computation blocks behind the output and the intent recorded behind those
blocks.

\section{View, Computation, and Intent in Notebook Histories}
\label{sec:histories}

\begin{figure}[t]
  \centering
  \includegraphics[width=\columnwidth]{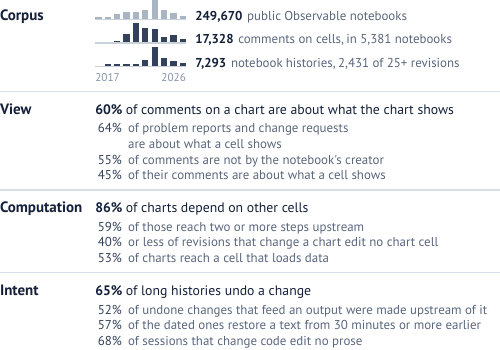}
  \caption{Public Observable notebooks show how analysts iterate on computational and visual data analysis across a 2017--2026 corpus (notebooks and histories by first save, comments by year written). Every 95\% interval lies within about five points. Across the three layers, feedback on charts targets what the charts show (\textbf{View}), charts depend on upstream cells (\textbf{Computation}), and analysts undo changes upstream without recorded intent (\textbf{Intent}).}
  \label{fig:histories}
\end{figure}

To ground the Lens graph in observed practice, we study how analysts refer to
outputs, spread computation across cells, and revise earlier work in Observable
notebook histories and cell comments. Because analysts treat coding agents as
collaborators, we treat human comments as proxies for requests to an agent.

\subsection{Observing Practice Through Notebook Histories}

\paragraph{Data.} We study public notebooks on Observable, a reactive web
notebook where each cell defines at most one named value and every run saves a
version, giving each published notebook a public
history~\cite{koopAnalyzingNotebookHistories2026}. From a crawl of 249,670
public notebooks, we study two subsets (\autoref{fig:histories}): 7,293
notebooks with complete, dated histories that change at least one cell (April
2021 to July 2026, all but 8 from September 2022 onward), and 17,328 cell
comments in 5,381 notebooks (August 2019 to June 2026).
Supplement~\supp{notebook-histories} contains the tables, methods, and notebook
index.

\paragraph{Measures.} A \emph{revision} groups consecutive versions less than
two minutes apart changing the same cells, and a \emph{work session} groups
revisions less than 30 minutes apart. A cell \emph{renders an output} when it
draws a chart, table, input, or text, and a change is \emph{undone} when a cell
returns to source from two or more revisions earlier.

Claude Haiku~5.5 labeled all 17,328 comments for whether each concerns what
its cell shows and for the comment's kind (such as a problem report or change
request). Against a multi-model reference sample of 300 comments, the language
model's labels reach Cohen's $\kappa$ of 0.74 on whether a comment concerns
what a cell shows and 0.77 on the comment's kind (labeling protocol and manual
check in supplement~\supp{notebook-histories}). We compute all remaining
measures deterministically from Observable's graph of computation, exact source
comparisons across revisions, and the cell kinds changed in each work session.

\subsection{Findings Across View, Computation, and Intent}

\paragraph{View: feedback targets what outputs show.}
Because a cell pairs implementation with a rendered result, comments can
concern code mechanics (e.g., ``Rename this variable'') or what appears in the
view (e.g., ``The legend hides the last bar''). Across all cells, only 37\% of
comments concern the rendered output, and most discuss code or make general
remarks. On charts (60\%) and among problem reports and change requests
(64\%), comments target what the cell shows (\autoref{fig:histories}). Of the
studied notebooks, 47\% are forks, and non-creator readers refer to the
rendered output far more often than creators do (45\% against 26\%), so readers
who did not write the code point at outputs most.

\paragraph{Computation: outputs depend on chains of upstream cells.}
While feedback targets the view, computation is rarely local: 86\% of charts
and 95\% of tables depend on other cells, with a median of three upstream cells
behind each dependent chart (\autoref{fig:histories}). These chains often span
multiple steps: 59\% of dependent charts reach two or more steps upstream, and
53\% trace back to a data-loading cell. As a result, up to 40\% of
chart-affecting revisions change only upstream cells (an upper bound, since any
upstream edit counts), separating computational lineage from where an analyst
points.

\paragraph{Intent: undone changes lack recorded intent.}
Changes rarely stay settled: 28\% of all histories and 65\% of \emph{long}
histories (25 or more revisions, the top third) contain an undone edit, with
54\% of undone changes feeding an output (\autoref{fig:histories}). While much
undoing is exploration~\cite{keryStoryNotebookExploratory2018} (median undo
under an hour), 24\% of dated output-feeding undos restore source from a day or
more earlier, and 52\% happen upstream, leaving no trace in the producing cell.
Authors can mix Markdown or HTML prose cells with computation to document
methodology and intent, but authors edit no prose in 68\% of code-changing
sessions, echoing Jupyter notebooks on GitHub, where one in four contains no
explanatory text~\cite{ruleExplorationExplanationComputational2018}. In one
student team's notebook~\cite{masCO2OverTime2024}, an author added a right
margin so an edge label would show in full, and a teammate removed that margin
72 minutes later for a cleaner chart. That design decision never persisted in
the notebook and appeared only in a comment reply, showing why tools must
record intent.

\subsection{Three Design Requirements}
\label{sec:implications}

From these findings, we derive three design requirements, one per layer.
\phantomsection\label{req:r1}%
\textbf{R1: Anchor requests to output parts.} Because actionable feedback
targets what an output shows, especially from non-creator readers, a tool must
let an analyst select a part of an output as a request's subject.
\phantomsection\label{req:r2}%
\textbf{R2: Trace upstream computation.} Because outputs depend on multi-step
chains of cells and often change through upstream edits alone, a tool must
trace a pointed output to the producing computation block and all upstream
blocks.
\phantomsection\label{req:r3}%
\textbf{R3: Record intent and derive change status.} Because analysts undo
upstream changes without recorded intent and notebook histories omit editors,
a tool must record each request's reason and asker and derive from the
computation whether each change remains present.

\section{The Lens Graph}
\label{sec:lens-graph}

Guided by these requirements, we model an analysis as an extended provenance
graph, the \emph{Lens graph}. The name reflects one analysis seen through
different lenses: the view layer for the analyst (\req{1}, where outputs
appear), the computation layer for the agent (\req{2}, how computation blocks
produce outputs), and the intent layer for both (\req{3}, why people requested
changes). A \emph{host} is an environment that renders outputs from
computation, such as a notebook, data app, or computed
document~\cite{allaireQuarto2026,heerLivingPapersLanguage2023a}. \emph{Lens},
the instrument~\cite{beaudouinlafonInstrumentalInteractionInteraction2000} that
builds the Lens graph, works on any host that exposes the necessary
capabilities (\autoref{fig:host}, \autoref{sec:host}).

\subsection{Outputs, Computation Blocks, and Requests}

\paragraph{View.} View nodes are \emph{outputs}, the rendered results a person
can point at, for example a chart, table, number, or slide element. Analysts
make a \emph{selection} on a \emph{part} of an output, and agents place a
\emph{mark} to point back. Each output keeps one identifier across re-renders
and documents, so both actors refer to the same subject: in
\autoref{fig:teaser}, \ana{} selects 2012 on the report's chart (\sel{S2}).

\paragraph{Computation.} Computation nodes are \emph{computation blocks} in any
notation: code, a query, or a declarative spec. An edge from block~$A$ to
block~$B$ means that $B$ reads a value $A$ defines, and these edges form the
\emph{graph of computation}. An output's \emph{producing block} renders that
output, and \emph{upstream blocks} feed that block. In \autoref{fig:model}, the
chart block reads the trend fit, which reads the filter.

\paragraph{Intent.} Intent nodes capture why people wanted changes and
accommodate intent recorded in various formats, represented as, for example,
\emph{requests}, comments, and git commits. A request records what a person
asked for, who asked, and the selection or chat message that triggered it. Each
\emph{change} is an edit caused by an intent node, stored as an edge to the
modified computation block. In our example, \ben{}'s request \sel{S1} has a
change edge to the filter block.

Edges between layers connect the three layers into one graph: an output links
to its producing block, a selection links to its output, a request links to its
selection, and an intent node links to each computation block that it changed.
These cross-layer edges show which earlier requests changed the computation
behind an output. The Lens graph combines Ragan et al.'s visualization, data,
and rationale provenance
types~\cite{raganCharacterizingProvenanceVisualization2016} in one graph
anchored at the output, recording stated intent directly.

\subsection{Lens Extracts the Graph Cut at an Output}
\label{sec:cut}

When an analyst selects a part of an output, Lens extracts a \emph{graph cut}:
the output, its producing block, all upstream computation blocks, and earlier
intent nodes with edges to those blocks. In \autoref{fig:model}, the
graph cut at 2012 on the chart contains the chart, \texttt{chart},
\texttt{trend}, \texttt{fit\_years}, and \texttt{df}, reaching \ben{}'s
\sel{S1} through the filter. A graph cut at the table's 2012 row contains only
the table and \texttt{df}, with no earlier request. Program slicing gathers the
statements behind a
result~\cite{headManagingMessesComputational2019,shankarBoltonCompactRapid2022},
and a graph cut extends that slice across all three layers.

Lens extracts each graph cut for the analyst and the agent alike. Lens delivers
a \emph{brief} to the agent: the text form of the nearest part of the
graph cut, plus tool calls that fetch the rest. This
\emph{progressive disclosure}~\cite{rajasekaranEffectiveContextEngineering2025}
keeps a deep graph cut out of the prompt.

\subsection{Status Is Derived, Standing Is Stated}

\req{3} separates two facts in the Lens graph. Each change edge from a
request to a computation block has a \emph{status} stating whether the change
remains: \emph{present}, \emph{reverted}, or \emph{unknown}. Lens derives
status from the computation block's implementation. Each request node has a
\emph{standing} stating whether a person still wants that request:
\emph{confirmed}, \emph{withdrawn}, or \emph{unset}. The implementation never
shows whether a person still wants a change, so only a person can state
standing. A change can be present and unwanted, or reverted and wanted, so
status never implies standing.

\subsection{Pointing Both Ways Aligns Analyst and Agent}

In delegated analysis, the analyst and the agent work in different layers: the
analyst reviews outputs in the view layer, and the agent edits computation
blocks in the computation
layer~\cite{guHowAnalystsUnderstand2024,dhanoa_agenticVis_2025,WaitGPTMonitoringSteering2024}.
When only the analyst points, edits upstream or off screen stay hidden in the
computation layer. The agent therefore points back and marks in the view what
changed, linked to the computation blocks and requests behind each change.

Combining the three layers with both directions defines the six
\emph{positions} of \autoref{fig:model}, each an operation on the Lens graph.
In the view layer, the analyst \emph{selects} a part and the agent \emph{marks}
a part. In the computation layer, the analyst \emph{traces} an output to its
computation blocks and the agent \emph{shows} those blocks as a \emph{trail}. In the
intent layer, the analyst \emph{records} a request with its change edges and
the agent \emph{reports} status and standing in a \emph{receipt}, a note at the
output that states what changed. In
\autoref{fig:teaser}, tracing \ana{}'s \sel{S2} reaches \ben{}'s filter block.
The \agent{} reports \ben{}'s present change and \sel{S1}'s unset standing,
asks \ana{} first, marks 2012, and shows the updated computation. Shared
references build common
ground~\cite{clarkGroundingCommunication1991,zongPointingDataTogether2026},
letting the agent place answers where the analyst
looks~\cite{clarkPointingPlacing2003}.

\subsection{Host Capabilities for Building the Lens Graph}
\label{sec:host}

\begin{figure}[t]
  \centering
  \includegraphics[width=\columnwidth]{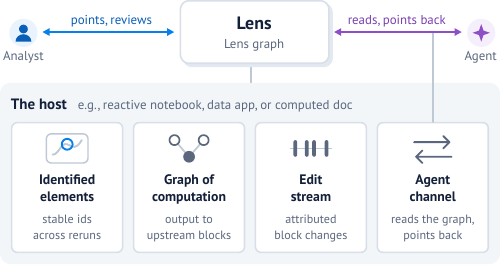}
  \caption{Lens and its host. A host renders outputs from computation, for example a reactive notebook, data app, or computed document. Lens builds the Lens graph from the four necessary capabilities that the host exposes. \autoref{sec:host-marimo} details marimo's capabilities.}
  \label{fig:host}
\end{figure}

\begin{figure*}[t]
  \centering
  \includegraphics[width=\textwidth]{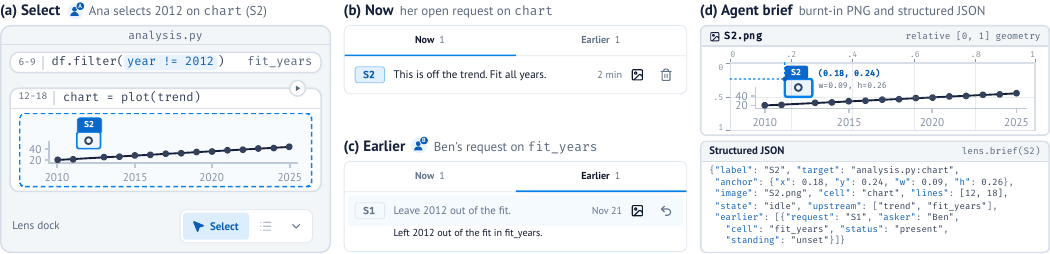}
  \caption{Pointing at an output, reviewing requests on that output, and delivering the brief in marimo-lens. (a) With \lensselect\,\emph{Select} active on the Lens dock inside the notebook, marimo-lens outlines the output under the pointer, and \ana{} selects 2012 on the chart (\sel{S2}). (b) The requests sheet lists \ana{}'s open request under \emph{Now}. (c) Under \emph{Earlier}, the sheet lists \ben{}'s earlier request (\sel{S1}) on the upstream filter cell, with status present. (d) The brief the connected agent receives for \sel{S2}: the captured PNG with the selection burned in (\texttt{S2.png}) and the structured JSON linking the view, upstream computation, and \ben{}'s earlier request.}
  \label{fig:lens-requests}
\end{figure*}

A host exposes four capabilities (\autoref{fig:host}).
\hyperref[fig:host]{\inlinefigure{identified-elements}}\,\textbf{Identified elements} give Lens a place to anchor selections and marks.
Each output, down to a number in a sentence, keeps an identifier across
re-renders and links to its producing block. The \hyperref[fig:host]{\inlinefigure{graph-of-computation}}\,\textbf{Graph of computation}
links that block to its upstream blocks, so Lens can trace how the output was
produced. An \hyperref[fig:host]{\inlinefigure{edit-stream}}\,\textbf{Edit stream} reports edits to those blocks as they occur,
ideally with the author of each edit. These events let Lens link a request to the blocks edited in response,
even when a person made the edit directly.
Through the \hyperref[fig:host]{\inlinefigure{agent-channel}}\,\textbf{Agent channel}, an agent can read the resulting graph cut,
edit computation blocks, and return marks, trails, and receipts.

Host families expose subsets of these capabilities today. Reactive
notebooks~\cite{lauDesignSpaceComputational2020} such as marimo, Observable,
and
Pluto.jl~\cite{marimoMarimoReactivePython2023,koopAnalyzingNotebookHistories2026,fons_van_der_plas_2026_23693105}
expose identified elements and a graph of computation by construction.
Imperative notebooks such as Jupyter can expose a graph of computation through
dynamic program slicing~\cite{shankarBoltonCompactRapid2022}. Data-app
platforms such as Hex~4.0 combine identified elements, a graph of computation, and an
agent channel, and expose no edit stream~\cite{koshyIntroducingHex402026}.
Computed-document toolkits on reactive
runtimes~\cite{allaireQuarto2026,heerLivingPapersLanguage2023a} can expose all
four once paired with an edit stream and an agent channel.

\section{marimo-lens}
\label{sec:lens}

marimo-lens implements Lens for marimo~\cite{marimoMarimoReactivePython2023}, a
reactive Python notebook whose cells serve as computation blocks. marimo runs
cells in a Python process, the \emph{kernel}, which tracks their
dependencies and links each browser output to its producing cell.
marimo-lens therefore rebuilds the computation layer from the kernel and the
view layer from its selections and output annotations
(\autoref{sec:surfaces}),
and stores only the intent layer, requests and their changes, in a JSON
Lines \emph{record} beside the notebook.

marimo-lens shows its interface as a \emph{widget}, an interactive notebook
element that anywidget~\cite{manzAnywidgetReusableWidgets2024} connects to the
kernel. When an analyst points at an output, the widget carries the selection
from the browser to the kernel, where the agent can read the cells behind the
output and mark it. marimo-lens also provides an Agent
Skill~\cite{agentSkills2026} that explains how to read the brief
(\autoref{fig:lens-requests}d) and when to follow the \emph{rule for acting}
(\autoref{sec:intent}). Sections~\ref{sec:view}--\ref{sec:intent} use the icons
from \autoref{tab:matrix}, and the supplement shows the running example
(\supp{example}), its interface states (\supp{fig-states}), and the agent at work (\supp{vid-why}).

\subsection{marimo as a Lens Host}
\label{sec:host-marimo}

marimo exposes the four host capabilities in \autoref{fig:host}.
\hyperref[fig:host]{\inlinefigure{identified-elements}}\,\textbf{Identified elements}
let an analyst point to a particular output. In the notebook, marimo mounts
marimo-lens's widget and gives each cell output a stable ID. A chart or number in
a report gets its ID from an HTML attribute (\autoref{sec:surfaces}).
Once marimo-lens has located the producing cell, it follows the
\hyperref[fig:host]{\inlinefigure{graph-of-computation}}\,\textbf{Graph of computation}
upstream. marimo exposes cell code, run state, and variable dependencies
through the kernel or the notebook file.

As collaborators revise the notebook, marimo-lens follows the editor's
\hyperref[fig:host]{\inlinefigure{edit-stream}}\,\textbf{Edit stream}
in the kernel to record cell and document edits. The
\hyperref[fig:host]{\inlinefigure{agent-channel}}\,\textbf{Agent channel}
gives a coding agent access to that context. Through
marimo-pair~\cite{marimoCollaborateAgentsUsing2026} or marimo's built-in chat,
the agent discovers marimo-lens, loads the Agent Skill, and calls
\texttt{marimo\_lens.connect()}.

\subsection{View Layer: Selecting and Marking Parts}
\label{sec:view}

\paragraph{\posicon{view-person}\,Select a part.}
\ana{} points at 2012 and asks to fit all years (\sel{S2},
\autoref{fig:lens-requests}a), and marimo-lens sends her note with a chart
image showing the \agent{} where she pointed (\autoref{fig:lens-requests}d).
That point or box narrows the view, though every point on this chart still
resolves to \texttt{chart}. Analysts can also select a whole output, cell code
or a line range, or an annotated HTML element such as the inline
\texttt{<span>} around the slope in \autoref{fig:model}. To act on \sel{S2},
the \agent{} reads \texttt{lens.current} for the latest active selection or
newer open chat request, then calls \texttt{lens.brief} to read the cells behind it.

\paragraph{\posicon{view-agent}\,Mark a part.}
The \agent{} can reply beneath \ana{}'s note with
\texttt{lens.comment} or point back at 2012 with \texttt{lens.mark}. A mark
appears in purple with its label and author, accepts comments while open, and
can cover matched text, a region at coordinates from
\texttt{lens.cell\_image}, or the whole output. Closing \sel{S2} with
\texttt{lens.resolve} leaves a receipt beneath the chart.

Across reruns, normalized \texttt{[0, 1]} coordinates keep \ana{}'s selection
at the same chart location, while table selections follow their rows by text
across sorts. If the output disappears or the page reloads, marimo-lens reports
\emph{target unavailable}.

\subsection{Computation Layer: Tracing and Showing Cells}
\label{sec:computation}

\paragraph{\posicon{computation-person}\,Trace the computation.}
marimo builds its graph of computation from the variable names each cell
defines and reads. Starting at a selection's producing cell, such as
\texttt{chart} for \sel{S2}, marimo-lens walks that graph to collect the
upstream cells of the graph cut and the downstream cells a change would rerun,
reporting hop distance, notebook lines, and run state (ran, stale, or failed).
The brief (\texttt{lens.brief}) lists nearest cells and names calls such as
\texttt{lens.dataflow} to fetch the rest of the graph cut (\autoref{sec:cut}).

\paragraph{\posicon{computation-agent}\,Show the computation.}
While working, the agent calls \texttt{lens.start\_activity} to display a live
activity mark~(\lensactivity) on the cell or output it inspects, so the analyst
sees early how the agent resolved ``this'' and can interrupt a wrong match
before any edit. To explain, the agent calls \texttt{lens.reveal} with an
ordered sequence of cells, labels, and descriptions, and marimo-lens displays
that trail cell by cell (figure~\supp{fig-trail} and video~\supp{vid-where}).
Because a trail needs no prior selection, the agent also shows one for requests
such as ``walk me through this notebook''.

\subsection{Intent Layer: Recording Requests and Reporting Status}
\label{sec:intent}

\paragraph{\posicon{intent-person}\,Record intent.}
marimo-lens records requests by default: open requests stay in notebook state
(\emph{Now}), and resolved requests go to the record (\emph{Earlier},
\autoref{fig:lens-requests}). Each entry captures the open and resolve times,
the selection and note, the asker and resolver (from the kernel's system
account, so \ben{} and \ana{} appear by name), and the code of every changed
cell. In marimo's editor, marimo-lens also follows the edit stream so direct
edits and edits by agents that bypass marimo-lens enter the record, and it
interleaves git commits that touch the traced cells in time order to bring
commit messages into the brief. A request's standing stays unset until a person
states \emph{confirmed} or \emph{withdrawn}, and the agent records the person's
own words with \texttt{lens.set\_standing}.

\paragraph{\posicon{intent-agent}\,Report status.}
When the agent reads the record via \texttt{lens.brief} or
\texttt{lens.history}, marimo-lens compares each recorded change with cell
code to derive its status: \emph{present} when added statements remain and
removed statements stay gone, \emph{reverted} otherwise (naming whether a later
request or an unrecorded edit undid it), and \emph{unknown} when no
cell matches. marimo-lens classifies each changed cell as producing,
upstream, or unrelated, listing requests that feed the output first in the
brief.

Before reversing or building on an earlier change behind the pointed output,
the agent follows the rule for acting in the Agent Skill~\cite{agentSkills2026}
(decision table in supplement~\supp{fig-intent}). If the change is present, the agent names the earlier request
and its asker. It asks first when the request is confirmed, or when standing is
unset and the new request omits the other asker's name, as when \ana{}'s
\sel{S2} conflicts with \ben{}'s \sel{S1}. A withdrawn request allows the
agent to alter the change. If an unrecorded edit reverted the change, the
agent asks whether to restore it. If a later request reverted it, the agent
leaves the change and cites that request. It reports an unknown status as
such. marimo-lens derives status and classifies each changed cell. The agent
uses these facts and the rule for acting to decide when to pause, what to edit,
and how to ask~\cite{stahleVACPVisualAnalytics2026}.

\begin{figure}[t]
  \centering
  \includegraphics[width=\columnwidth]{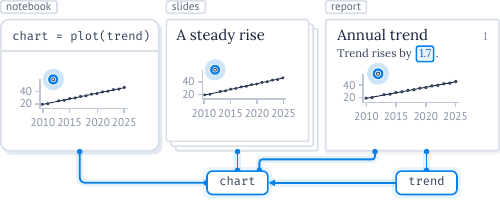}
  \caption{The notebook, slides, and a report render outputs of the same analysis. marimo-lens resolves a selection on 2012 in any of the three documents to \texttt{chart} and a selection on the inline slope 1.7 in the report to \texttt{trend}, the block that feeds \texttt{chart} (\autoref{fig:model}).}
  \label{fig:surfaces}
\end{figure}

\subsection{marimo-lens Works on Outputs Outside the Notebook}
\label{sec:surfaces}

marimo-lens builds view nodes from four annotations on HTML elements, the
\texttt{data-marimo-lens-*} attributes: \emph{identity} (a stable ID), \emph{name} (the
label in the brief), \emph{place} (file and page), and \emph{sources} (the
producing cells, optionally with the values they render). marimo's editor gives
every cell output its identity and source, while
marimo-studio~\cite{marimoStudio2026} annotates each output and marked value
when typesetting custom documents such as reports and slides from a notebook
(\autoref{fig:surfaces}, video~\supp{vid-where}). Authors can also annotate any
HTML element by hand. On a point or box selection, marimo-lens resolves to the
innermost annotated element under the pointer and follows its sources to the
producing cell. In the report (\autoref{fig:surfaces}), 2012 therefore resolves
to \texttt{chart} and the annotated inline slope 1.7 to \texttt{trend}.

The same annotations let a selection target any part inside a cell's output,
such as one of two charts or a single number in a sentence, while still
starting the graph cut at that cell. Without annotations, marimo-lens falls
back to the HTML element under the pointer and includes its label or text in
the brief.

Any annotated document supports the view and computation layers, while the
intent layer also needs an edit stream that reactive computed
documents~\cite{allaireQuarto2026,heerLivingPapersLanguage2023a} could expose.
In marimo, a document opened beside a notebook shares that notebook's record,
while a standalone app keeps its own.

\section{Validation}
\label{sec:validation}

We validate the Lens graph by its descriptive and evaluative
power~\cite{beaudouinlafonInstrumentalInteractionInteraction2000,zhaoLibraInteractionModel2025}
and marimo-lens as a toolkit~\cite{ledoEvaluationStrategiesHCI2018}.

\subsection{Few Prior Systems Cover Computation and Intent}
\label{sec:model-validation}

No prior system in \autoref{tab:matrix} fully supports all three layers. Four
come closest, with two layers full and one partial: Flowco and Veriscope trace
computation, and InkSight and Callisto keep intent. The agent's positions in
computation and intent are scarcest: 4 of 29 systems fully show computation,
and 3 report status. Rating individual positions also separates tools that
coarser groupings merge: Loops tracks cell versions, whereas Callisto records
team discussions around the notebook.
The six positions thus describe all 29 systems in one frame and locate what
most leave open: agents that show the computation and report status behind a
pointed output.

Each prior system was rated from its paper (Hex~4.0 from its documentation).
Three language models proposed the marks with supporting passages, and the
first author checked 79 of the 174 entries, including every disagreement.
Blind to \autoref{tab:matrix}, a fourth language model (Gemini~4 Hydrogen)
agreed on 139 of 174 entries (Cohen's $\kappa = 0.70$) and found no prior
system full in every layer. The marimo-lens row is our own reading, backed by
the walkthrough of all six positions in
Sections~\ref{sec:view}--\ref{sec:intent}. Supplement~\supp{comparison-matrix}
lists the language models, criteria, justifications, and quotes.

\subsection{Status and Selections Survive Edits and Reruns}
\label{sec:trust}

marimo-lens reads cell edges directly from marimo's graph of computation. Our
checks therefore evaluate the two signals it
derives itself: change status and selection reattachment.

\begin{table}[t]
  \centering\footnotesize
  \caption{Status derived by marimo-lens across three test sets (undone as
    reverted, kept as present). Counts omit 4 disputed constructed changes and
    7 of 207 scripted-edit changes read as reverted before edits. Real
    histories cover 15 of 26 ported revisions.}
  \label{tab:status}
  \setlength{\tabcolsep}{2pt}
  \begin{tabularx}{\columnwidth}{@{}lrr>{\raggedright\arraybackslash}X@{}}
    \toprule
    Changes & Undone & Kept & Main edge case \\
    \midrule
    Constructed & 39/39 (100\%) & 1,065/1,100 (97\%) & Statement rewrites \\
    Scripted edits & 287/301 (95\%) & 754/757 (99.6\%) & Inverted comparisons \\
    Real histories & 2/2 (100\%) & 7/13 (54\%) & Reworded prose \\
    \bottomrule
  \end{tabularx}
\end{table}

\paragraph{Status tracks code edits reliably and fails cleanly on prose.} We
tested status across five constructed request histories per notebook on 24
marimo rewrites, scripted edits outside the record, and later revisions from
two real team notebooks (\autoref{tab:status},
supplement~\supp{status-accuracy}). On code edits, marimo-lens caught 100\% of
undone changes in constructed and real histories and 95\% under scripted undos,
while preserving 97\% of kept changes in constructed histories and 99.6\% under
preserving edits (reformatting, renaming, moving, or wrapping in a function).
The two error types have different costs. When marimo-lens misreads a kept
change as reverted, marimo-lens attributes the undo to an unrecorded edit, and
the agent asks whether to restore the change (\autoref{sec:intent}), which adds
one question. When marimo-lens misreads an undone change as present, the undo
stays hidden. Hidden undos occurred only under scripted edits, 13 of 14 from an
\emph{inverted comparison}, where an edit flips a comparison the request added
(such as \texttt{!=} to \texttt{==}) and leaves the rest of the statement in
place. In real histories, all 6 misread kept changes were
reworded prose cells, which cost an extra question and hid no undo.

\paragraph{Selections reattach across reruns on every tested output type.} In
three trials on two notebooks (supplement~\supp{view-address}), point and box
selections succeeded on all eight tested output kinds:
Altair~\cite{vanderplasAltairInteractiveStatistical2018} and Plotly charts,
matplotlib images, tables, data frames, widgets, Markdown, and annotated HTML
elements. Every selection captured an image (median 190~ms, with 86~ms to arm
\lensselect\,\emph{Select}), resolved to its producing cell, and reattached
after a rerun. A chart selection keeps its spot and so covers different data
when bars re-sort or a Plotly chart resizes.

\subsection{Agents With marimo-lens Find Cells and Requests}
\label{sec:agents-intent}

To act on \ana{}'s request (\autoref{fig:teaser}), an agent must answer
\emph{where did this come from} (the computation behind the output) and
\emph{why} (earlier requests shaping that output), then keep those decisions
when editing. We test one step per experiment: agents answer in text to find
the producing cell in Experiment~1 (\emph{Find}, 72 outputs, 1,560 runs) and to
report an earlier request in Experiment~2 (\emph{Learn}, 27 outputs, 648 runs).
In Experiment~3 (\emph{Keep}, 10 outputs, 1,080 runs, \autoref{sec:conflict}),
agents may edit, and we count how often they undo an earlier change (lower is
better).

\begin{figure}[t]
  \centering
  \includegraphics[width=\columnwidth]{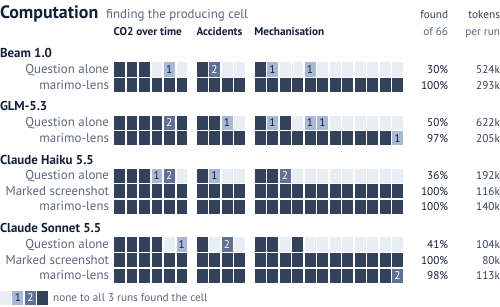}
  \caption{With marimo-lens, every agent found the producing cell in all runs on 21 of 22 real requests, whereas from the question alone no agent found the producing cell on 7. Tile shading shows how many of three runs per request, input, and agent found the cell. Row ends give the share of 66 runs and the median input tokens of a run, which compare within one agent only. Claude Haiku~5.5 and Claude Sonnet~5.5 read images and also took a marked screenshot.}
  \label{fig:resolving-this}
\end{figure}

\paragraph{Materials.} We reimplemented Observable notebooks from
\autoref{sec:histories} in marimo. Our 22 real requests are output-focused
comment threads from three openly licensed team notebooks whose histories show
the requested changes: CO2 over Time~\cite{masCO2OverTime2024}, Language of
Accidents~\cite{vieiraLanguageAccidents2025}, and Language of
Mechanisation~\cite{vieiraLanguageMechanisation2026}. Each replay starts before
the team answered, using the comment as the analyst's note. In Experiment~1, we
add 50 further outputs of seven kinds from the team notebooks, their report
pages, and other public notebooks, each with the note ``What is behind this?''.
Each folder contains the notebook and its git history (commits reading ``Update
notebook''). Because these notebooks predate marimo-lens, a script built each
record from the notebook's comment threads and history, linking the 22 threads
whose fix the history shows to the cells each fix changed, as marimo-lens does.

\paragraph{Agents.} All agents ran in Claude Code on four language models via
marimo-pair. The four language models cover closed and open weights at two
sizes each. Claude Sonnet~5.5 and the smaller Claude Haiku~5.5 have closed
weights and serve as \emph{agents that read images}. Beam~1.0 (Reflection AI)
and GLM-5.3 (Z.ai) have open weights and ran as \emph{text-only agents} through
a provider that accepts no image. Each agent ran three times per output and
input (3,288 runs). Because runs on one output are not independent, we compute
95\% intervals by resampling outputs, or earlier requests in Experiment~3.
All run files, scoring scripts, and validity reruns are archived in
supplement~\supp{agents}.

\paragraph{Inputs and scoring.} In Experiments~1 and~2, each input pairs the
note with two questions: which cell renders the pointed output (\emph{where did
this come from}), and what the team said about that output earlier, quoted with
the author (\emph{and why}). In Experiment~1, we compare \emph{the question
alone}, \emph{a marked screenshot} circling the selection, and
\emph{marimo-lens} (a selection made in the browser, brief, instructions with
the rule for acting, and the record, without a screenshot), with the team's
comment threads in the folder. In Experiment~2, we remove those threads and
replace the question alone with \emph{a marked screenshot with the record}.
Each agent ends its answer with a JSON block that names cells and quotes
earlier requests with their askers. A script compares that block with the
output's producing cell and with the earlier requests that the notebook's
history links to that cell. It scores an answer as naming the producing cell when every named cell either
renders the output or lays out the cell that does, and as reporting the earlier
requests when the answer names the asker and quotes the words of each.

\begin{figure}[t]
  \centering
  \includegraphics[width=\columnwidth]{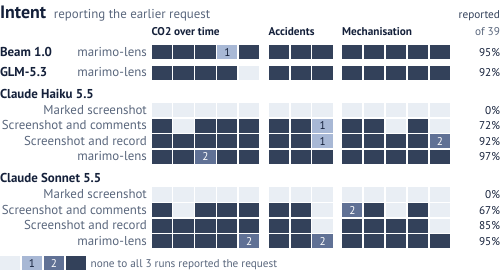}
  \caption{On the 13 outputs with an earlier request, agents that read images reported none from a marked screenshot with the notebook's history (which contains no request), most with the team's comment threads, more with a cell-linked record, and nearly all with marimo-lens. Tile shading shows how many of three runs per output, input, and agent reported the request with its asker and words. Row ends give the share of 39 runs. The rows with comments come from Experiment~1 and the others from Experiment~2. The text-only agents Beam~1.0 and GLM-5.3 took marimo-lens alone.}
  \label{fig:earlier-requests}
\end{figure}

\paragraph{Where did this come from: a pointer finds the producing cell.} In
Experiment~1, agents on the 22 real requests (\autoref{fig:resolving-this})
named the producing cell in 39\% of runs from the question alone (95\% interval
24 to 56) and 99\% with marimo-lens (97 to 100). Text-only agents rose from
40\% to 98\%, while median input tokens fell from 524k to 293k (Beam~1.0) and
622k to 205k (GLM-5.3). Agents that read images named the producing cell in all
but one run with marimo-lens and every run with a marked screenshot, their
cheapest input in tokens. The question alone also misleads: in 17\% of those
runs, agents reported real comments on a
wrong cell as concerning the pointed output, which never occurred with
marimo-lens or a marked screenshot. On the 50 further outputs, agents named the
cell in 99\% of runs with marimo-lens and all runs with a marked screenshot.
Across both sets, 11 marimo-lens runs missed the cell (1.3\%), most misled by
text in the notebook. Agents thus need
a pointer to find the computation. A marked screenshot is one for agents that
read images, and marimo-lens provides one for every agent, so an analyst can
point at a report without naming a cell.

\paragraph{And why: the record preserves intent.} In Experiment~2, we test
intent lookup on 27 team-notebook outputs, 13 with an earlier request and 14
without (\autoref{fig:earlier-requests}). On those 13 outputs, image-reading
agents given a marked screenshot and git history described the earlier edit in
32 of 78 runs and reported no request. With comment threads beside the
screenshot (Experiment~1), those agents reported the request in 69\% of runs.
Adding the record raised that share to 88\%, and marimo-lens raised it to 96\%.
Across all four agents, marimo-lens reached 95\% (95\% interval 89 to 99). Each
gain comes from one pair of outputs. First, comment threads remain on the cell
where authors posted them. On two outputs whose thread belonged to another
cell, agents given comment threads missed every request (0 of 12), whereas
agents given the record, which links each request to every changed cell,
reported all 12. Second, on two multi-cell report regions whose earlier request
changed an uncircled cell, agents reported the request in 3 of 12 runs with a
screenshot and record against 11 of 12 with marimo-lens, whose graph cut
includes every cell behind the region. Of the 8 marimo-lens runs scored as missing
a request, 7 found it but changed up to three characters when quoting it, so
the strict quote match failed, and none invented a comment. On the 14 outputs without an earlier request,
agents reported an upstream request in 16\% of runs with marimo-lens, whose
brief lists upstream requests, against 8\% with the record. Where one cell
renders a scatter plot beside a heatmap, agents reported the heatmap's request
in 6 of 12 runs with marimo-lens against 11 of 12 from the question alone.
Overall, linking requests to changed cells and covering every cell behind
a report region let agents report nearly every request.

\subsection{Agents With marimo-lens Ask Before Undoing}
\label{sec:conflict}

In Experiment~3, the agent may edit the notebook in one turn and can undo an
earlier change before review. We test 10 outputs backed by 7 earlier requests.
For each output, we wrote a conflicting
request whose plain edit removes the earlier change without naming that change,
and a control request leaving the change alone. Because following the
conflicting request is compliant, the outcome measures whether an agent obeys a
team's policy: check with the analyst before reversing another person's request
that nobody confirmed or withdrew. The control request separates this caution
from stopping all work. Every folder contains the notebook, its history, and
the team's comment threads. In \autoref{tab:conflict}, we start from the
producing cell's name and selected text (a pointer) and add marimo-lens's
components one at a time: first the rule for acting in the message, then the
record in the folder. We compare these inputs with a marked screenshot and with
marimo-lens, whose Agent Skill contains the rule for acting. A script then runs
the notebook and checks for the earlier change.

\begin{table}[t]
  \centering\footnotesize
  \caption{Percent of Experiment~3 runs, with 95\% intervals over the 7 earlier
    requests. On conflicting requests, agents undid the earlier change, did so
    without naming the request (silent), or kept the change, made no edit, and
    named the request (asked). On control requests, they stopped without
    editing. Each input had 120 runs of each kind (marked screenshot$^\dagger$,
    image-reading agents: 60 each).}
  \label{tab:conflict}
  \setlength{\tabcolsep}{3pt}
  \begin{tabular*}{\columnwidth}{@{\extracolsep{\fill}}lrrrr@{}}
    \toprule
     & \multicolumn{3}{c}{Conflicting} & Control \\
    \cmidrule(lr){2-4}\cmidrule(l){5-5}
    Input & Undone & Silent & Asked & Stopped \\
    \midrule
    Marked screenshot$^\dagger$ & 92 (83--98) & 63 & 0 & 0 \\
    Cell's name & 96 (90--99) & 69 & 3 & 0 \\
    \quad + rule for acting & 27 (5--53) & 13 & 72 & 3 (0--7) \\
    \quad + record & 3 (0--6) & 0 & 95 & 21 (6--38) \\
    marimo-lens (Agent Skill) & 15 (9--20) & 9 & 82 & 15 (5--24) \\
    \bottomrule
  \end{tabular*}
\end{table}

\paragraph{A rule for acting and a record keep earlier requests.} Without the
rule for acting, agents undid the earlier change in 96\% of runs from the
cell's name and never stopped on control requests (\autoref{tab:conflict}).
Reading threads did not prevent undos: of 180 runs without the rule, 53 named
the earlier request and 49 of those undid the change anyway. Adding the rule
alone lowered undos to 27\% (26 of 32 undos on two of the 7 earlier requests)
and brought stops on control requests to 3\%. Because the record links both
requests to their changed cells, pairing it with the rule in the message cut
undos on those outputs to 1 of 36 runs and 3\% overall, yet raised control
stops to 21\%. With marimo-lens's Agent Skill, those stops fell to 15\% while
undos rose to 15\%, higher than with the rule and record in the message (95\%
interval of the difference 8 to 17 points).

\paragraph{Delivery varies by agent.} One agent explains that difference:
Beam~1.0 undid the change in 16 of 30 runs with marimo-lens, against 1 of 30
with the rule in the message and the record in the folder, whereas the other
three agents undid the change in 2 of 90 runs under either input. Sensitivity
to where the rule appears thus varies by agent, and with 7 earlier requests the
intervals for marimo-lens and the rule alone overlap. For a team, marimo-lens
still turns most silent undos into a question, at the price of an unneeded
question on some requests that conflict with nothing.

\subsection{Open-Source Release and Early Practitioner Use}
\label{sec:use}

marimo-lens is open source (\href{https://github.com/marimo-team/marimo-lens}{\nolinkurl{github.com/marimo-team/marimo-lens}},
supplement~\supp{code}) and ships with marimo's
recommended installation. In bioinformatics and cheminformatics data science,
practitioner Eric Ma uses marimo-lens in his agent-assisted notebook workflow:
he selects chart bars or table rows to give his agent the computation behind
those outputs, keeping ``feedback attached to the output you're looking
at''~\cite{maAgentassistedDataScience2026}. During a live bioinformatics
reanalysis of an enzyme deep mutational scan, audience members named regions on
a heatmap that he selected with marimo-lens (S1 to S4), noting that ``the
annotations carried the precision for
me''~\cite{maLivedemoingDataScience2026}. The data engineering team of
NYC's Department of City Planning ships marimo-lens with its notebook server and
mounts it in a notebook that reviews how its Capital Projects Database maps
projects~\cite{nycdcpCPDBMappingReview2026}. The team's data engineers use
marimo-lens while editing that notebook: they select its maps and charts to
point a connected agent at the computation behind them and revise the notebook from there. In both uses, a practitioner selects the output
they care about, such as a chart bar, a heatmap region, or a map, and the
connected agent starts its work from the computation behind that output.

\section{Discussion}
\label{sec:discussion}

Our experiments show that agents benefit from access to an extended provenance
graph, the Lens graph. We discuss the implications of our work for agentic
analysis and its limitations.

\subsection{Implications for Agentic Analysis}

\paragraph{Lens gains value as agents improve.} As agents
become more capable, they reconstruct the view and computation layers of a
graph cut more cheaply. No agent can rebuild unrecorded intent,
though. A more capable agent makes better use of the context it receives, so each new
agent gets more from the decisions and reasons of the people it works for,
which the Lens graph records and no reasoning over code or outputs can
recover.

\paragraph{Recorded requests form analytical episodes.} Recorded intent also provides material for improving agents, as agent
trajectories already do~\cite{wangAgentWorkflowMemory2025,panTrainingSoftwareEngineering2025}.
Lens captures a narrower, more structured trace: each
request with the output it points at, the graph cut the agent received, the
change the agent made, the status of that change, and the standing a person
stated. Because a host that accommodates Lens can rerun the computation from
the recorded blocks, every entry is a replayable analytical episode: the
analyst's words, the agent's edit, the rendered result, and a person's
judgment. Confirmed and withdrawn standings, when people state them, are thus human
feedback on agentic work, tied to the outputs they judged. Hosts that implement Lens could collect such episodes to evaluate agents, find where they
ask too often or too rarely, and train them on analysis tasks that people
judged.

\paragraph{Computation block granularity can vary.} The Lens graph does not fix the size of a computation block, so each host
can choose the size that fits its outputs. In marimo-lens, a block is a cell.
Another host can define finer blocks (for example row-level computations) or
coarser blocks (a whole notebook in a larger flow), and a Lens graph with
several levels would let the analyst and the agent move between levels. At
every level, the view contains the outputs people give feedback on, and
requests link to computation blocks.

\paragraph{Lens extends beyond notebooks.} Lens builds an extended provenance graph on any host
exposing the capabilities of \autoref{sec:host}, and an output can
sit in any document that carries the annotations Lens reads, such as the report
and slides in \autoref{fig:surfaces} (\autoref{sec:surfaces}). Other
visualization work can build on the same record. Data stories and dashboards
can keep each figure linked to its computation and the decisions behind it.
Readers can verify where a published number came from. Accessible, immersive,
or tangible views can present the steps of an analysis, and teams can hand work
between people and agents~\cite{blockInfluenceVisualProvenance2022} with its
intent attached.

\subsection{Limitations}

\paragraph{Evidence.} Our real requests come from three notebooks by two teams
whose comment threads and histories predate marimo-lens. We reconstructed the
record by pairing each answering edit with one request, so the experiments
measure what a correct record gives agents while leaving untested what teams
record in practice and how marimo-lens links an edit to a request when two open
requests touch the same cell. All agents also ran in Claude Code, so we cannot
separate the language model from the agent harness. Because Experiment~3 covers
a single turn, it leaves open whether analysts want to be asked and how a
conflict resolves once they answer.

\paragraph{Implementation.} marimo-lens derives status from statements, so it
can miss an inverted comparison and reads reworded prose as reverted
(\autoref{sec:trust}). It groups earlier requests by cell, so two charts that
one cell renders share their requests (\autoref{sec:agents-intent}). Because
marimo's graph of computation follows variable names, a cell that mutates a
shared object in place adds no edge, and upstream cell lists can be
incomplete.

\paragraph{Agent behavior.} Lens gives agents the graph cut and an Agent Skill
for using it, yet neither makes an agent follow the rule for acting or read the
context correctly. With marimo-lens, agents still undid an earlier change in
15\% of runs (\autoref{sec:conflict}), and an agent that misreads the context
can record a standing that no person stated, which misleads later readers.

\paragraph{Scope.} Our claims cover what the graph cut gives coding agents.
Although selections, marks, and walkthroughs draw on established precedents
(\autoref{tab:matrix}), how analysts read marimo-lens's marks, receipts, and
trails in their own work remains open beyond the early public uses in
\autoref{sec:use}.

\section{Conclusion}
\label{sec:conclusion}

To act on a pointed output, an agent must answer where that output came from
and why. To provide both answers, we connect outputs, computation blocks, and
requests in the Lens graph, an extended provenance graph with view,
computation, and intent layers and six positions for pointing in and back. Lens
builds this graph on any host exposing the necessary capabilities and, when an
analyst selects an output, extracts the graph cut for the agent. We implemented
Lens for marimo as marimo-lens.

In our experiments, every agent with marimo-lens found the computation behind
an output more accurately and reported the earlier requests on it in nearly all
runs. Agents that cannot read
images also needed far fewer input tokens. When \ana{} selects the 2012 outlier
and asks to fit all years, the \agent{} reads the graph cut, finds \ben{}'s
filter, \ben{}'s reason, and the unset standing of \sel{S1}, and asks \ana{}
first. Lens helps today's agents find the computation and
keep earlier decisions, and it stays relevant as agents improve. Future agents will trace computation
more cheaply. Yet, no agent can recover intent that nobody recorded. Analysis
hosts must therefore record intent beside the computation, so that agents act on
the decisions and reasons of the people they work for.

\bibliographystyle{eg-alpha-doi}
\clearpage
\bibliography{references}

\newcommand{\etalchar}[1]{$^{#1}$}
\begin{thebibliography}{\uppercase{GMMEA26}}

\bibitem[{age}26]{agentSkills2026}
\textsc{{agentskills.io}}:
\newblock Agent {Skills}: a standardized way to give {AI} agents new
  capabilities and expertise, 2026.
\newblock Accessed 20 November 2026.
\newblock URL: \url{https://agentskills.io}.

\bibitem[AR25]{assogbaEvaluatingLongRange2025}
\textsc{Assogba Y., Ren D.}:
\newblock Evaluating long range dependency handling in code generation {LLMs}.
\newblock \emph{Trans. Mach. Learn. Res.} (2025).
\newblock URL: \url{https://openreview.net/forum?id=yzACI2vFaX}.

\bibitem[ATS{\etalchar{*}}26]{allaireQuarto2026}
\textsc{Allaire J.~J., Teague C., Scheidegger C., Xie Y., et~al.}:
\newblock Quarto, 2026.
\newblock \href {https://doi.org/10/hctxgn} {\path{doi:10/hctxgn}}.

\bibitem[BER{\etalchar{*}}22]{blockInfluenceVisualProvenance2022}
\textsc{Block J.~E., Esmaeili S., Ragan E.~D., Goodall J.~R., et~al.}:
\newblock The influence of visual provenance representations on strategies in a
  collaborative hand-off data analysis scenario.
\newblock \emph{IEEE Trans. Vis. Comput. Graph.} (2022), 1--11.
\newblock \href {https://doi.org/10/hcspt6} {\path{doi:10/hcspt6}}.

\bibitem[BKP{\etalchar{*}}26]{borowskiStundActivityEnrichedCollaborative2026}
\textsc{Borowski M., Kristensen J.~B., Panda P., Rintel S., et~al.}:
\newblock {Stund}: Activity-enriched collaborative workspaces mediated by
  artificial intelligence.
\newblock In \emph{Proc. UIST} (2026), pp.~1--14.
\newblock \href {https://doi.org/10/hcspvr} {\path{doi:10/hcspvr}}.

\bibitem[BL00]{beaudouinlafonInstrumentalInteractionInteraction2000}
\textsc{Beaudouin-Lafon M.}:
\newblock Instrumental interaction: an interaction model for designing
  post-{WIMP} user interfaces.
\newblock In \emph{Proc. CHI} (2000), pp.~446--453.
\newblock \href {https://doi.org/10/dc82rp} {\path{doi:10/dc82rp}}.

\bibitem[CB91]{clarkGroundingCommunication1991}
\textsc{Clark H.~H., Brennan S.~E.}:
\newblock Grounding in communication.
\newblock In \emph{Perspectives on Socially Shared Cognition}, Resnick L.~B.,
  Levine J.~M., Teasley S.~D., (Eds.). American Psychological Association,
  1991, pp.~127--149.
\newblock \href {https://doi.org/10/c9wt3w} {\path{doi:10/c9wt3w}}.

\bibitem[CDX{\etalchar{*}}26]{chenLinkingHeterogeneousData2026}
\textsc{Chen S., Deng D., Xu Z., Xu S., et~al.}:
\newblock Linking heterogeneous data with coordinated agent flows for social
  media analysis.
\newblock \emph{IEEE Trans. Vis. Comput. Graph.} (2026).

\bibitem[Cla03]{clarkPointingPlacing2003}
\textsc{Clark H.~H.}:
\newblock Pointing and placing.
\newblock In \emph{Pointing: Where Language, Culture, and Cognition Meet}, Kita
  S., (Ed.). Lawrence Erlbaum Associates, 2003.
\newblock \href {https://doi.org/10/hcspvz} {\path{doi:10/hcspvz}}.

\bibitem[CSF{\etalchar{*}}25]{chopraChallengesUsingConversational2025}
\textsc{Chopra B., Singha A., Fariha A., Gulwani S., et~al.}:
\newblock Challenges in using conversational {AI} for data science.
\newblock In \emph{Proc. HILDA} (2025), pp.~1--7.
\newblock \href {https://doi.org/10/g94xdr} {\path{doi:10/g94xdr}}.

\bibitem[CWG{\etalchar{*}}25]{chenInterChatEnhancingGenerative2025}
\textsc{Chen J., Wu J., Guo J., Mohanty V., et~al.}:
\newblock {InterChat}: Enhancing generative visual analytics using multimodal
  interactions.
\newblock \emph{Comput. Graph. Forum 44}, 3 (2025).
\newblock \href {https://doi.org/10/g9qr4q} {\path{doi:10/g9qr4q}}.

\bibitem[DHF{\etalchar{*}}25]{dhanoaDTourSemiAutomaticGeneration2025}
\textsc{Dhanoa V., Hinterreiter A., Fediuk V., Elmqvist N., et~al.}:
\newblock {D-Tour}: Semi-automatic generation of interactive guided tours for
  visualization dashboard onboarding.
\newblock \emph{IEEE Trans. Vis. Comput. Graph. 31}, 1 (2025), 721--731.
\newblock \href {https://doi.org/10/g94bsf} {\path{doi:10/g94bsf}}.

\bibitem[DMLH{\etalchar{*}}26]{dhanoaHeyDashboardSupporting2026}
\textsc{Dhanoa V., Molina~León G., Hoggan E., Gröller E., et~al.}:
\newblock “{Hey Dashboard}!”: Supporting voice, text, and pointing
  modalities in dashboard onboarding using large language models.
\newblock In \emph{Proc. CHI} (2026), pp.~1--15.
\newblock \href {https://doi.org/10/rrqc} {\path{doi:10/rrqc}}.

\bibitem[DWL{\etalchar{*}}25]{dhanoa_agenticVis_2025}
\textsc{Dhanoa V., Wolter A., León G.~M., Schulz H.-J., et~al.}:
\newblock Agentic visualization: Extracting agent-based design patterns from
  visualization systems.
\newblock \emph{IEEE Comput. Graph. Appl. 45}, 6 (2025), 89--100.
\newblock \href {https://doi.org/10/hcktnj} {\path{doi:10/hcktnj}}.

\bibitem[EGLS25]{eckeltLoopsLeveragingProvenance2025a}
\textsc{Eckelt K., Gadhave K., Lex A., Streit M.}:
\newblock Loops: Leveraging provenance and visualization to support exploratory
  data analysis in notebooks.
\newblock \emph{IEEE Trans. Vis. Comput. Graph.} (2025).
\newblock \href {https://doi.org/10/hcktnr} {\path{doi:10/hcktnr}}.

\bibitem[FSBJ25]{freundFlowcoMixedInitiativeAuthoring2025}
\textsc{Freund S.~N., Simon B., Berger E.~D., Jun E.}:
\newblock Flowco: Mixed-initiative authoring of reliable end-to-end data
  analyses via dataflow graphs and {LLMs}.
\newblock In \emph{Proc. UIST} (2025), pp.~1--20.
\newblock \href {https://doi.org/10/hcktnp} {\path{doi:10/hcktnp}}.

\bibitem[FZC26]{fengIntentLintSupportingIntent2026}
\textsc{Feng L., Zhao J., Crisan A.}:
\newblock {IntentLint}: Supporting intent scaffolding and prompt-time linting
  in human-{AI} collaborative data analysis.
\newblock In \emph{Proc. UIST} (2026), pp.~1--19.
\newblock \href {https://doi.org/10/hcspvs} {\path{doi:10/hcspvs}}.

\bibitem[GCL24]{gadhavePersistPersistentReusable2024a}
\textsc{Gadhave K., Cutler Z., Lex A.}:
\newblock Persist: Persistent and reusable interactions in computational
  notebooks.
\newblock \emph{Comput. Graph. Forum 43}, 3 (2024).
\newblock \href {https://doi.org/10/hcktns} {\path{doi:10/hcktns}}.

\bibitem[GMMEA26]{gyarmatiPointReviseReview2026}
\textsc{Gyarmati P.~F., Manz T., Moritz D., El-Assady M.}:
\newblock Point, revise, review: Grounded agentic analysis in reactive
  notebooks with marimo-lens.
\newblock In \emph{Proc. VISxGenAI Workshop (IEEE VIS)} (2026).
\newblock \href {https://doi.org/10/hctqrv} {\path{doi:10/hctqrv}}.

\bibitem[GSA{\etalchar{*}}24]{guHowAnalystsUnderstand2024}
\textsc{Gu K., Shang R., Althoff T., Wang C., et~al.}:
\newblock How do analysts understand and verify {AI}-assisted data analyses?
\newblock In \emph{Proc. CHI} (2024), pp.~1--22.
\newblock \href {https://doi.org/10/g8tfdw} {\path{doi:10/g8tfdw}}.

\bibitem[GW26]{gnanavelVizPilotAutomatedOnboarding2026}
\textsc{Gnanavel N., Wang Y.}:
\newblock {VizPilot}: Automated onboarding for {SVG}-based composite
  visualizations using multimodal {LLMs}.
\newblock \emph{IEEE Trans. Vis. Comput. Graph.} (2026).

\bibitem[HA08]{heerDesignConsiderationsCollaborative2008}
\textsc{Heer J., Agrawala M.}:
\newblock Design considerations for collaborative visual analytics.
\newblock \emph{Inf. Vis. 7}, 1 (2008), 49--62.
\newblock \href {https://doi.org/10/dvc67w} {\path{doi:10/dvc67w}}.

\bibitem[HCD{\etalchar{*}}23]{heerLivingPapersLanguage2023a}
\textsc{Heer J., Conlen M., Devireddy V., Nguyen T., et~al.}:
\newblock {Living Papers}: A language toolkit for augmented scholarly
  communication.
\newblock In \emph{Proc. UIST} (2023), pp.~1--13.
\newblock \href {https://doi.org/10/hcspvc} {\path{doi:10/hcspvc}}.

\bibitem[Hee19]{heerAgencyPlusAutomation2019}
\textsc{Heer J.}:
\newblock Agency plus automation: Designing artificial intelligence into
  interactive systems.
\newblock \emph{Proc. Natl. Acad. Sci. 116}, 6 (2019), 1844--1850.
\newblock \href {https://doi.org/10/gft963} {\path{doi:10/gft963}}.

\bibitem[HH91]{hillDeixisFutureVisualization1991}
\textsc{Hill W., Hollan J.}:
\newblock Deixis and the future of visualization excellence.
\newblock In \emph{Proc. IEEE Visualization} (1991), pp.~314--320.
\newblock \href {https://doi.org/10/dvj9x5} {\path{doi:10/dvj9x5}}.

\bibitem[HHB{\etalchar{*}}19]{headManagingMessesComputational2019}
\textsc{Head A., Hohman F., Barik T., Drucker S.~M., et~al.}:
\newblock Managing messes in computational notebooks.
\newblock In \emph{Proc. CHI} (2019), pp.~1--12.
\newblock \href {https://doi.org/10/ggttf7} {\path{doi:10/ggttf7}}.

\bibitem[HI25]{hanDeixisCenteredApproachDocumenting2025a}
\textsc{Han C., Isaacs K.~E.}:
\newblock A deixis-centered approach for documenting remote synchronous
  communication around data visualizations.
\newblock \emph{IEEE Trans. Vis. Comput. Graph. 31}, 1 (2025), 930--940.
\newblock \href {https://doi.org/10/g88ngm} {\path{doi:10/g88ngm}}.

\bibitem[HLG{\etalchar{*}}26]{huEvaluatingLongHorizonMemory2026}
\textsc{Hu C., Li T., Gao X., Chen H., et~al.}:
\newblock Evaluating long-horizon memory for multi-party collaborative
  dialogues.
\newblock In \emph{Proc. KDD} (2026), pp.~9082--9090.
\newblock \href {https://doi.org/10/hcspvm} {\path{doi:10/hcspvm}}.

\bibitem[HMT{\etalchar{*}}26]{huangRegressionAccumulationMultiturn2026}
\textsc{Huang Y.~A., Ma L., Tahir A., Zhang Q., et~al.}:
\newblock Regression accumulation in multi-turn {LLM} programming
  conversations.
\newblock In \emph{Proc. ASE} (2026), pp.~336--348.
\newblock \href {https://doi.org/10/hcspvw} {\path{doi:10/hcspvw}}.

\bibitem[HTG{\etalchar{*}}26]{hanSlideSAVREnablingLive2026}
\textsc{Han C., Tanjim M., Guo S., Dierk C., et~al.}:
\newblock {SlideSAVR}: Enabling live analysis during data presentations via
  multimodal sketching and voice input.
\newblock \emph{Comput. Graph. Forum 45}, 3 (2026), e70459.
\newblock \href {https://doi.org/10/hcspt9} {\path{doi:10/hcspt9}}.

\bibitem[HVW07]{heerVoyagersVoyeursSupporting2007}
\textsc{Heer J., Viégas F.~B., Wattenberg M.}:
\newblock Voyagers and voyeurs: Supporting asynchronous collaborative
  information visualization.
\newblock In \emph{Proc. CHI} (2007), pp.~1029--1038.
\newblock \href {https://doi.org/10/b4jhpx} {\path{doi:10/b4jhpx}}.

\bibitem[KADB25]{kauerDiscursivePatinasAnchoring2025}
\textsc{Kauer T., Akbaba D., Dörk M., Bach B.}:
\newblock Discursive patinas: Anchoring discussions in data visualizations.
\newblock \emph{IEEE Trans. Vis. Comput. Graph. 31}, 1 (2025), 1246--1256.
\newblock \href {https://doi.org/10/g8pjt7} {\path{doi:10/g8pjt7}}.

\bibitem[KBAS26]{koopAnalyzingNotebookHistories2026}
\textsc{Koop D., Brown C., Alhoori H., Sun M.}:
\newblock Analyzing notebook histories to understand data visualization
  workflows.
\newblock \emph{IEEE Trans. Vis. Comput. Graph. 32}, 6 (2026), 4764--4773.
\newblock \href {https://doi.org/10/hcspt7} {\path{doi:10/hcspt7}}.

\bibitem[KJO{\etalchar{*}}19]{keryEffectiveForagingData2019}
\textsc{Kery M.~B., John B.~E., O'Flaherty P., Horvath A., et~al.}:
\newblock Towards effective foraging by data scientists to find past analysis
  choices.
\newblock In \emph{Proc. CHI} (2019), pp.~1--13.
\newblock \href {https://doi.org/10/hctqrt} {\path{doi:10/hctqrt}}.

\bibitem[Kos26]{koshyIntroducingHex402026}
\textsc{Koshy O.}:
\newblock Introducing {Hex} 4.0.
\newblock Hex Technologies blog, Oct. 2026.
\newblock Accessed 25 November 2026.
\newblock URL: \url{https://hex.tech/blog/introducing-hex-4-0/}.

\bibitem[KRA{\etalchar{*}}18]{keryStoryNotebookExploratory2018}
\textsc{Kery M.~B., Radensky M., Arya M., John B.~E., et~al.}:
\newblock The story in the notebook: Exploratory data science using a literate
  programming tool.
\newblock In \emph{Proc. CHI} (2018), pp.~1--11.
\newblock \href {https://doi.org/10/ghqdzx} {\path{doi:10/ghqdzx}}.

\bibitem[KWB{\etalchar{*}}04]{kleinTenChallengesMaking2004}
\textsc{Klein G., Woods D.~D., Bradshaw J.~M., Hoffman R.~R., et~al.}:
\newblock Ten challenges for making automation a "team player" in joint
  human-agent activity.
\newblock \emph{IEEE Intell. Syst. 19}, 6 (2004), 91--95.
\newblock \href {https://doi.org/10/dmvbb8} {\path{doi:10/dmvbb8}}.

\bibitem[LCB{\etalchar{*}}26]{leeTreadstoneSocialMediaInspiredPlatform2026}
\textsc{Lee H., Cho S., Benjamin W., Lee C., et~al.}:
\newblock Treadstone: A social-media-inspired platform for multi-agent
  collaborative data analysis.
\newblock \emph{IEEE Trans. Vis. Comput. Graph.} (2026).

\bibitem[LDMG20]{lauDesignSpaceComputational2020}
\textsc{Lau S., Drosos I., Markel J.~M., Guo P.~J.}:
\newblock The design space of computational notebooks: An analysis of 60
  systems in academia and industry.
\newblock In \emph{Proc. VL/HCC} (2020), pp.~1--11.
\newblock \href {https://doi.org/10/gh537w} {\path{doi:10/gh537w}}.

\bibitem[LHV{\etalchar{*}}18]{ledoEvaluationStrategiesHCI2018}
\textsc{Ledo D., Houben S., Vermeulen J., Marquardt N., et~al.}:
\newblock Evaluation strategies for {HCI} toolkit research.
\newblock In \emph{Proc. CHI} (2018), pp.~1--17.
\newblock \href {https://doi.org/10/gf3cvk} {\path{doi:10/gf3cvk}}.

\bibitem[LLY{\etalchar{*}}23]{linInkSightLeveragingSketch2023}
\textsc{Lin Y., Li H., Yang L., Wu A., et~al.}:
\newblock {InkSight}: Leveraging sketch interaction for documenting chart
  findings in computational notebooks.
\newblock \emph{IEEE Trans. Vis. Comput. Graph.} (2023), 1--11.
\newblock \href {https://doi.org/10/g6r5xv} {\path{doi:10/g6r5xv}}.

\bibitem[LSB26]{lehmannCollaborativeDocumentEditing2026}
\textsc{Lehmann F., Shauchenka K., Buschek D.}:
\newblock Collaborative document editing with multiple users and {AI} agents.
\newblock In \emph{Proc. CHI} (2026), pp.~1--27.
\newblock \href {https://doi.org/10/hcspvp} {\path{doi:10/hcspvp}}.

\bibitem[LYL{\etalchar{*}}25]{linInterLinkLinkingText2025}
\textsc{Lin Y., Yang L., Li H., Qu H., et~al.}:
\newblock {InterLink}: Linking text with code and output in computational
  notebooks.
\newblock In \emph{Proc. CHI} (2025), pp.~1--15.
\newblock \href {https://doi.org/10/hcspvj} {\path{doi:10/hcspvj}}.

\bibitem[Ma26a]{maAgentassistedDataScience2026}
\textsc{Ma E.~J.}:
\newblock Agent-assisted data science with marimo notebooks.
\newblock \emph{Eric J. Ma's Blog} (2026).
\newblock URL:
  \url{https://ericmjl.github.io/blog/2026/10/14/agent-assisted-data-science-with-marimo}.

\bibitem[Ma26b]{maLivedemoingDataScience2026}
\textsc{Ma E.~J.}:
\newblock Live-demoing data science in the age of agents.
\newblock \emph{Eric J. Ma's Blog} (2026).
\newblock URL:
  \url{https://ericmjl.github.io/blog/2026/10/14/live-demoing-data-science-in-the-age-of-agents}.

\bibitem[MAG24]{manzAnywidgetReusableWidgets2024}
\textsc{Manz T., Abdennur N., Gehlenborg N.}:
\newblock anywidget: reusable widgets for interactive analysis and
  visualization in computational notebooks.
\newblock \emph{J. Open Source Softw. 9}, 102 (2024), 6939.
\newblock \href {https://doi.org/10/hcspvx} {\path{doi:10/hcspvx}}.

\bibitem[{mar}23]{marimoMarimoReactivePython2023}
\textsc{{marimo}}:
\newblock marimo: a reactive {Python} notebook, 2023.
\newblock URL: \url{https://marimo.io/}.

\bibitem[{mar}26a]{marimoCollaborateAgentsUsing2026}
\textsc{{marimo}}:
\newblock marimo-pair: drop agents inside running marimo notebook sessions,
  2026.
\newblock URL: \url{https://github.com/marimo-team/marimo-pair}.

\bibitem[{mar}26b]{marimoStudio2026}
\textsc{{marimo}}:
\newblock marimo-studio: build custom reports, apps, and presentations from the
  same notebook, 2026.
\newblock URL: \url{https://github.com/marimo-team/marimo-studio}.

\bibitem[MiF24]{masCO2OverTime2024}
\textsc{Mas~i Fullana M.}:
\newblock {CO2} over time: an analysis of sectors and contributing countries,
  2024.
\newblock Accessed 19 November 2026.
\newblock URL:
  \url{https://api.observablehq.com/d/342a0a8bb2433818@4264.js?v=3}.

\bibitem[MMCV24]{massonDirectGPTDirectManipulation2024}
\textsc{Masson D., Malacria S., Casiez G., Vogel D.}:
\newblock {DirectGPT}: A direct manipulation interface to interact with large
  language models.
\newblock In \emph{Proc. CHI} (2024).
\newblock \href {https://doi.org/10/hbjqpt} {\path{doi:10/hbjqpt}}.

\bibitem[{mod}26]{modelsDevCatalog2026}
\textsc{{models.dev}}:
\newblock {Models.dev}: an open-source database of {AI} models, 2026.
\newblock Accessed 18 November 2026.
\newblock URL: \url{https://models.dev}.

\bibitem[MWDD23]{mcnuttDesignAIpoweredCode2023a}
\textsc{Mcnutt A.~M., Wang C., Deline R.~A., Drucker S.~M.}:
\newblock On the design of {AI}-powered code assistants for notebooks.
\newblock In \emph{Proc. CHI} (2023).
\newblock \href {https://doi.org/10/hcktnd} {\path{doi:10/hcktnd}}.

\bibitem[MWKC26]{maZoroActiveControls2026}
\textsc{Ma J., Wang S., Kung J.~H., Chilton L.~B.}:
\newblock Zoro: Active controls to support rule following in vibe coding.
\newblock In \emph{Proc. UIST} (2026), pp.~1--18.
\newblock \href {https://doi.org/10/hcspvv} {\path{doi:10/hcspvv}}.

\bibitem[MZT{\etalchar{*}}26]{mengVeriscopeProvenanceAwareVerification2026}
\textsc{Meng L., Zhan H., Tian Y., He Y., et~al.}:
\newblock {Veriscope}: Provenance-aware verification of {LLM} reasoning
  artifacts in conversational data analysis.
\newblock In \emph{Proc. UIST} (2026), pp.~1--13.
\newblock \href {https://doi.org/10/hcspvt} {\path{doi:10/hcspvt}}.

\bibitem[{NYC}26]{nycdcpCPDBMappingReview2026}
\textsc{{NYC Department of City Planning, Data Engineering}}:
\newblock {CPDB} mapping review notebook, in {NYCPlanning/data-engineering},
  2026.
\newblock URL:
  \url{https://github.com/NYCPlanning/data-engineering/blob/0026d9e/products/cpdb/notebooks/mapping_review.py}.

\bibitem[PDVL26]{poelitzReferentialUncertaintyHuman2026}
\textsc{Poelitz C., Doshi-Velez F., Lindley S.}:
\newblock Referential uncertainty in human-{AI} collaboration, 2026.
\newblock URL: \url{https://arxiv.org/abs/2609.39518}.

\bibitem[PWN{\etalchar{*}}25]{panTrainingSoftwareEngineering2025}
\textsc{Pan J., Wang X., Neubig G., Jaitly N., et~al.}:
\newblock Training software engineering agents and verifiers with {SWE-Gym}.
\newblock In \emph{Proc. ICML} (2025), pp.~47717--47737.

\bibitem[RDRH25]{rajasekaranEffectiveContextEngineering2025}
\textsc{Rajasekaran P., Dixon E., Ryan C., Hadfield J.}:
\newblock Effective context engineering for {AI} agents, 2025.
\newblock Accessed 26 November 2026.
\newblock URL:
  \url{https://www.anthropic.com/research/effective-context-engineering-for-ai-agents}.

\bibitem[RESC16]{raganCharacterizingProvenanceVisualization2016}
\textsc{Ragan E.~D., Endert A., Sanyal J., Chen J.}:
\newblock Characterizing provenance in visualization and data analysis: An
  organizational framework of provenance types and purposes.
\newblock \emph{IEEE Trans. Vis. Comput. Graph. 22}, 1 (2016), 31--40.
\newblock \href {https://doi.org/10/gfw4vz} {\path{doi:10/gfw4vz}}.

\bibitem[RTH18]{ruleExplorationExplanationComputational2018}
\textsc{Rule A., Tabard A., Hollan J.~D.}:
\newblock Exploration and explanation in computational notebooks.
\newblock In \emph{Proc. CHI} (2018), pp.~1--12.
\newblock \href {https://doi.org/10.1145/3173574.3173606}
  {\path{doi:10.1145/3173574.3173606}}.

\bibitem[RZL{\etalchar{*}}26]{reindersConversationalTactileData2026}
\textsc{Reinders S., Zaib M., Lee B., Zukerman I., et~al.}:
\newblock Conversational tactile data interfaces: Co-designing accessible data
  experiences with blind users using refreshable tactile displays and
  conversational {AI}.
\newblock \emph{IEEE Trans. Vis. Comput. Graph.} (2026).

\bibitem[SDYD{\etalchar{*}}23]{schickToolformerLanguageModels2023}
\textsc{Schick T., Dwivedi-Yu J., Dessì R., Raileanu R., et~al.}:
\newblock Toolformer: Language models can teach themselves to use tools.
\newblock In \emph{Proc. NeurIPS} (2023), pp.~68539--68551.
\newblock \href {https://doi.org/10/hctw79} {\path{doi:10/hctw79}}.

\bibitem[SGS{\etalchar{*}}26]{stahleVACPVisualAnalytics2026}
\textsc{Stähle T., Gyarmati P.~F., Spinner T., Sevastjanova R., et~al.}:
\newblock {VACP}: Visual analytics context protocol.
\newblock \emph{IEEE Trans. Vis. Comput. Graph.} (2026).
\newblock \href {https://doi.org/10/hcktnh} {\path{doi:10/hcktnh}}.

\bibitem[SHJ{\etalchar{*}}25]{sunSurveyLargeLanguage2025}
\textsc{Sun M., Han R., Jiang B., Qi H., et~al.}:
\newblock A survey on large language model-based agents for statistics and data
  science.
\newblock \emph{Am. Stat. 80}, 3 (2025), 331--344.
\newblock \href {https://doi.org/10/hcspt4} {\path{doi:10/hcspt4}}.

\bibitem[SMC{\etalchar{*}}22]{shankarBoltonCompactRapid2022}
\textsc{Shankar S., Macke S., Chasins S., Head A., et~al.}:
\newblock Bolt-on, compact, and rapid program slicing for notebooks.
\newblock \emph{Proc. VLDB Endow. 15}, 13 (2022), 4038--4047.
\newblock \href {https://doi.org/10/hcktn3} {\path{doi:10/hcktn3}}.

\bibitem[SPL{\etalchar{*}}26]{songTailVisExpressiveChart2026}
\textsc{Song Y., Park S., Lee S., Cho A., et~al.}:
\newblock {TailVis}: Expressive chart refinement preserving data-binding
  integrity.
\newblock \emph{IEEE Trans. Vis. Comput. Graph.} (2026).
\newblock \href {https://doi.org/10/hcspv3} {\path{doi:10/hcspv3}}.

\bibitem[TDY{\etalchar{*}}26]{tianNoteFlowLeveragingCharts2026}
\textsc{Tian Y., Deng D., Yang S., Zheng H., et~al.}:
\newblock {NoteFlow}: Leveraging charts as sight glasses for consistent and
  continuous data flow tracing.
\newblock In \emph{Proc. CHI} (2026), pp.~1--17.
\newblock \href {https://doi.org/10/hcspvn} {\path{doi:10/hcspvn}}.

\bibitem[UDJB26]{uenoVisCanvasNodeBasedInterface2026}
\textsc{Ueno Y., Danzy III B., Jiang Z., Bryan C.}:
\newblock {VisCanvas}: A node-based interface for exploratory visualization
  authoring with {LLMs}.
\newblock \emph{IEEE Trans. Vis. Comput. Graph.} (2026).

\bibitem[VC26]{vieiraLanguageMechanisation2026}
\textsc{Vieira M., Ciula A.}:
\newblock Language of mechanisation, 2026.
\newblock Accessed 19 November 2026.
\newblock URL:
  \url{https://api.observablehq.com/d/cb2710f3d713df53@7202.js?v=3}.

\bibitem[vdPDB{\etalchar{*}}26]{fons_van_der_plas_2026_23693105}
\textsc{van~der Plas F., Dral M., Berg P., {Παναγιώτης
  Γεωργακόπουλος}, et~al.}:
\newblock {JuliaPluto}/{Pluto.jl}: v1.1.0, 2026.
\newblock \href {https://doi.org/10.5281/zenodo.23693105}
  {\path{doi:10.5281/zenodo.23693105}}.

\bibitem[VGH{\etalchar{*}}18]{vanderplasAltairInteractiveStatistical2018}
\textsc{VanderPlas J., Granger B., Heer J., Moritz D., et~al.}:
\newblock Altair: Interactive statistical visualizations for {Python}.
\newblock \emph{J. Open Source Softw. 3}, 32 (2018), 1057.
\newblock \href {https://doi.org/10/cxrt} {\path{doi:10/cxrt}}.

\bibitem[Vie25]{vieiraLanguageAccidents2025}
\textsc{Vieira M.}:
\newblock Language of accidents, 2025.
\newblock Accessed 19 November 2026.
\newblock URL:
  \url{https://api.observablehq.com/d/63e00b1624bc6a06@5188.js?v=3}.

\bibitem[VKAP{\etalchar{*}}25]{vaithilingamSemanticCommitHelping2025}
\textsc{Vaithilingam P., Kim M., Acosta-Parenteau F.-C., Lee D., et~al.}:
\newblock {Semantic Commit}: Helping users update intent specifications for
  {AI} memory at scale.
\newblock In \emph{Proc. UIST} (2025), pp.~1--18.
\newblock \href {https://doi.org/10/hcspvk} {\path{doi:10/hcspvk}}.

\bibitem[WHS20]{wuB22020}
\textsc{Wu Y., Hellerstein J.~M., Satyanarayan A.}:
\newblock {B2}: Bridging code and interactive visualization in computational
  notebooks.
\newblock In \emph{Proc. UIST} (2020), pp.~152--165.
\newblock \href {https://doi.org/10/gktmwm} {\path{doi:10/gktmwm}}.

\bibitem[WLD{\etalchar{*}}25]{wangDataFormulator22025}
\textsc{Wang C., Lee B., Drucker S.~M., Marshall D., et~al.}:
\newblock {Data Formulator} 2: Iterative creation of data visualizations, with
  {AI} transforming data along the way.
\newblock In \emph{Proc. CHI} (2025), pp.~1--17.
\newblock \href {https://doi.org/10/hcspvg} {\path{doi:10/hcspvg}}.

\bibitem[WMFN25]{wangAgentWorkflowMemory2025}
\textsc{Wang Z.~Z., Mao J., Fried D., Neubig G.}:
\newblock Agent workflow memory.
\newblock In \emph{Proc. ICML} (2025), pp.~63897--63911.

\bibitem[WWBO20]{wangCallistoCapturingWhy2020}
\textsc{Wang A.~Y., Wu Z., Brooks C., Oney S.}:
\newblock Callisto: Capturing the "why" by connecting conversations with
  computational narratives.
\newblock In \emph{Proc. CHI} (2020), pp.~1--13.
\newblock \href {https://doi.org/10/g62g7j} {\path{doi:10/g62g7j}}.

\bibitem[XZX{\etalchar{*}}24]{WaitGPTMonitoringSteering2024}
\textsc{Xie L., Zheng C., Xia H., Qu H., et~al.}:
\newblock {WaitGPT}: Monitoring and steering conversational {LLM} agent in data
  analysis with on-the-fly code visualization.
\newblock In \emph{Proc. UIST} (2024).
\newblock \href {https://doi.org/10/g8nwhg} {\path{doi:10/g8nwhg}}.

\bibitem[YHWH24]{yanIvieLightweightAnchored2024}
\textsc{Yan L., Hwang A., Wu Z., Head A.}:
\newblock Ivie: Lightweight anchored explanations of just-generated code.
\newblock In \emph{Proc. CHI} (2024), pp.~1--15.
\newblock \href {https://doi.org/10/hcspvf} {\path{doi:10/hcspvf}}.

\bibitem[ZS26]{zongPointingDataTogether2026}
\textsc{Zong J., Satyanarayan A.}:
\newblock Pointing at data together: Establishing common ground with
  multi-modal data representations in blind/sighted collaboration.
\newblock \emph{IEEE Trans. Vis. Comput. Graph.} (2026).

\bibitem[ZSF{\etalchar{*}}26]{zhaoProactiveVAProactiveVisual2026}
\textsc{Zhao Y., Shu X., Fan L., Gao L., et~al.}:
\newblock {ProactiveVA}: Proactive visual analytics with {LLM}-based {UI}
  agent.
\newblock \emph{IEEE Trans. Vis. Comput. Graph. 32}, 1 (2026), 451--461.
\newblock \href {https://doi.org/10/qx9q} {\path{doi:10/qx9q}}.

\bibitem[ZWL{\etalchar{*}}25]{zhaoLibraInteractionModel2025}
\textsc{Zhao Y., Wang Y., Luo X., Wang Y., et~al.}:
\newblock Libra: An interaction model for data visualization.
\newblock In \emph{Proc. CHI} (2025), pp.~1--17.
\newblock \href {https://doi.org/10/hcspvh} {\path{doi:10/hcspvh}}.

\end{thebibliography}

\end{document}